\newif\iflncs
\newif\iflipics
\newif\ifacm

\iflipics\lncsfalse\acmfalse\fi
\ifacm\lncsfalse\fi

\PassOptionsToPackage{svgnames,x11names,dvipsnames}{xcolor}
\PassOptionsToPackage{breaklinks}{hyperref}

\iflipics
\documentclass[a4paper,USenglish,cleveref,autoref,thm-restate]{lipics-v2021}
\else\ifacm
\documentclass[acmsmall,acmthm=false]{acmart}
 \else\iflncs
\documentclass[orivec]{llncs} 
\else
\documentclass[12pt]{article}
\usepackage[left=3cm,right=3cm]{geometry}
\fi\fi\fi

\iflipics
\let\paragraph\subparagraph
\fi

\usepackage{xcolor}
\usepackage{tikz}
\usetikzlibrary{patterns}

\usepackage{color}
\usepackage{array,tabularx}
\usepackage{paralist}
\usepackage{enumerate}
\usepackage[algoruled,vlined,english]{algorithm2e}
\usepackage[color=green!20]{todonotes}
\usepackage{hyperref}
\usepackage{url}
\usepackage{xspace}
\usepackage[draft]{fixme}
\usepackage{verbatim}
\usepackage{graphicx}
\usepackage{amssymb}
\usepackage{amsmath} 
\usepackage{listings}

\iflipics\else\ifacm\else
\usepackage{authblk} 
\fi\fi

\iflipics
\theoremstyle{plain}
\newtheorem{corol}[theorem]{Corollary}
\newtheorem{obs}[theorem]{Observation}
\newtheorem{openproblem}[theorem]{Open Problem}
\else\iflncs
\spnewtheorem{obs}{Observation}{\bfseries}{\itshape}
\spnewtheorem{prop}{Proposition}{\bfseries}{\itshape}
\spnewtheorem{corol}{Corollary}{\bfseries}{\itshape}
\spnewtheorem{openproblem}{Open Problem}{\bfseries}{\itshape}
\else
\usepackage{amsthm}
\newtheorem{theorem}{Theorem}[section]
\newtheorem{conjecture}[theorem]{Conjecture}
\newtheorem{lemma}[theorem]{Lemma}

\theoremstyle{definition}
\newtheorem{definition}[theorem]{Definition}

\newtheorem{example}[theorem]{Example}
\newtheorem{remark}[theorem]{Remark}
\newtheorem{obs}[theorem]{Observation}
\newtheorem{corol}[theorem]{Corollary}
\newtheorem{openproblem}[theorem]{Open Problem}
\fi\fi

\let\com=\newcommand
\com{\bthm}{\begin{theorem}}
\com{\ethm}{\end{theorem}}
\com{\bdfn}{\begin{definition}}
\com{\edfn}{\end{definition}}
\com{\blem}{\begin{lemma}}
\com{\elem}{\end{lemma}}
\com{\bcor}{\begin{corol}}
\com{\ecor}{\end{corol}}
\com{\bexm}{\begin{example}}
\com{\eexm}{\end{example}}
\com{\bobs}{\begin{obs}}
\com{\eobs}{\end{obs}}

\com{\bprf}{\begin{proof}}
\iflncs
\com{\eprf}{\qed\end{proof}}
\else
\com{\eprf}{\end{proof}}
\fi

\newcommand{\myref}[2]{\hyperref[#1]{\arabic{#1}$_{#2}$}}

\let\vect=\vec
\renewcommand{\vec}[1]{\mathbf{#1}}
\newcommand{\tuple}[1]{\langle #1 \rangle}
\newcommand{\cvz}[0]{\mathbf{0}}  

\newcommand{\ints}{\ensuremath{\mathbb Z}\xspace}

\newcommand{\rats}{\ensuremath{\mathbb Q}\xspace}

\newcommand{\reals}{\ensuremath{\mathbb R}\xspace}

\newcommand{\convhull}[0]{\operatorname{conv.hull}}
  \newcommand{\cone}[0]{\mathrm{cone}}

\newcommand{\transitions}{\poly{Q}}
\newcommand{\distransitions}{\poly{R}}
\newcommand{\dpm}[0]{R}
\newcommand{\dct}{\poly{D}}

\newcommand{\trcv}[2]{\ensuremath{\bigl(\begin{smallmatrix}{#1}\hfill\\{#2}\hfill\end{smallmatrix}\bigr)}}

\newcommand{\rfcoeff}[0]{a}

\newcommand{\poly}[1]{{\mathcal #1}}
\newcommand{\inthull}[1]{{#1}_I}

\newcommand{\slc}[0]{\ensuremath{\mathit{SLC}}\xspace}

\newcommand{\lrf}[0]{\ensuremath{\mathit{LRF}}\xspace}
\newcommand{\mlrf}[0]{\ensuremath{\mathit{M\Phi RF}}\xspace}
\newcommand{\mlrfs}[0]{\ensuremath{\mathit{M\Phi RFs}}\xspace}

\newcommand{\lrfs}[0]{\ensuremath{\mathit{LRFs}}\xspace}
\newcommand{\llrf}[0]{\ensuremath{\mathit{LLRF}}\xspace}
\newcommand{\llrfs}[0]{\ensuremath{\mathit{LLRFs}}\xspace}

\newcommand{\mlrfq}[0]{\mbox{EM$\Phi$RF}\ensuremath{(\rats)}\xspace}
\newcommand{\mlrfz}[0]{\mbox{EM$\Phi$RF}\ensuremath{(\ints)}\xspace}

\newcommand{\trans}[0]{{\mbox{\tiny T}}}

\newcommand{\while}[0]{\ensuremath{\mathtt{while}\xspace}}
\newcommand{\wdo}[0]{\ensuremath{\mathtt{do}}\xspace}

\newcommand{\diff}[1]{\ensuremath{\Delta #1}}

\newcommand{\ptime}[0]{\ensuremath{\mathsf{PTIME}}\xspace}
\newcommand{\coNP}[0]{\ensuremath{\mathsf{coNP}}\xspace}

\newcommand{\proj}[2]{{\operatorname{proj}_{#1}{(#2)}}}
\newcommand{\ccone}[0]{{\operatorname{rec.cone}}}

\newcommand{\qt}[1]{\bar{#1}}
\newcommand{\field}{\ensuremath{\mathbb K}}
\newcommand{\lineof}[2][\reals]{#1#2}
\newcommand{\lspan}{\operatorname{span}}
\newcommand{\bkwopsym}[0]{\ensuremath{F}}
\newcommand{\bkwop}[1]{\ensuremath{{\bkwopsym}(#1)}}
\newcommand{\bkwopiter}[2]{\ensuremath{{\bkwopsym}^{#2}(#1)}}
\newcommand{\lineality}{\operatorname{lineality}}
\newcommand{\img}{\operatorname{im}}

\newcommand{\matenv}[1]{\begin{pmatrix} #1 \end{pmatrix} }

\newcommand{\nonegfunc}[1]{\ensuremath{\operatorname{pos.func}(#1)}}

\title{Deciding the Existence of Multiphase-Linear Ranking Functions for Affine Loops}
\date{}
\iflipics
\titlerunning{Deciding \mlrf Existence for Affine Loops}
\author{Samir Genaim}{Complutense University of Madrid, Spain}{sgenaim@ucm.es}{}{}
\authorrunning{S. Genaim}
\Copyright{Samir Genaim}
\ccsdesc[500]{Theory of computation~Logic and verification}
\ccsdesc[300]{Theory of computation~Program verification}
\keywords{Ranking functions, termination, linear-constraint loops,
  affine loops, recession cones, decidability}
\hideLIPIcs  \else\ifacm
\author{Samir Genaim}
\orcid{0000-0002-7176-1881}
\email{sgenaim@ucm.es}
\affiliation{\institution{Complutense University of Madrid}
  \city{Madrid}
  \country{Spain}}
\acmJournal{TOCL}
\setcopyright{none}
\ccsdesc[500]{Theory of computation~Logic and verification}
\ccsdesc[300]{Theory of computation~Program verification}
\keywords{Ranking functions, termination, linear-constraint loops,
  affine loops, recession cones, decidability}
\else\iflncs
\author{Samir Genaim}
\institute{Complutense University of Madrid (UCM), Spain}
\else
\author{Samir Genaim\thanks{sgenaim@ucm.es}}
\affil{Complutense University of Madrid, Spain}
\fi\fi\fi

\newcommand{\usepaperabstract}{\begin{abstract}
Multiphase-linear ranking functions (\mlrfs) are a class of
  lexicographic ranking functions that has been well studied for
  single-path linear-constraint (\slc) loops. For such loops, the
  existence of a \mlrf of a given depth (the number of its components)
  is decidable, and even in \ptime over the rationals, but
  decidability without a bound on the depth has remained open, even
  for affine loops, i.e., loops whose update is an affine
  transformation. We settle this problem for affine loops: the
  existence of a \mlrf is decidable over the rationals, the reals, and
  the integers, and the minimal depth can be computed.
Building on a characterization of \mlrfs by Ben-Amram et
  al.~\cite{Ben-AmramDG19}, we describe the problem by a decreasing
  sequence of cones of directions, which decides the existence of a
  \mlrf once it stabilizes, but need not stabilize in general.
For affine loops, stabilization can fail only because of directions
  along which the loop can expand indefinitely, which we call
  eigen-pairs.
We remove such directions by a quotient construction that preserves
  the existence and the depth of \mlrfs and maps affine loops to
  affine loops, and we prove, using a fixed-point argument, that
  without eigen-pairs the cones stabilize.
For general \slc loops, we discuss the obstacles to extending this
  result. Finally, we show that the minimal depth of a \mlrf can be
  exponential in the bit size of the loop, even for affine loops in
  two variables.
\end{abstract}}

\begin{document}

\ifacm\usepaperabstract\fi
\iflncs\pagestyle{plain}\fi
\maketitle
\iflncs\thispagestyle{plain}\fi

\ifacm\else
\usepaperabstract
\fi

\section{Introduction}
\label{sec:intro}

Proving termination is a central problem in program verification, and
ranking functions are the standard tool for it. A ranking function maps
program states to a well-founded domain and decreases in every
transition, which implies termination since a well-founded order has no
infinite descending chains.
A large body of work studies theoretical and practical aspects of
(1) \emph{lexicographic-linear ranking functions} (\llrfs), which are
tuples of linear functions that decrease lexicographically,
and
(2) \emph{single-path linear-constraint} (\slc) loops, which are
``while'' loops whose guard and update are given by a conjunction of
linear constraints over the current and the next values of the
variables.
The variables can range over the reals, rationals or integers,
and the choice of the domain affects the complexity of the
corresponding decision problems, see~\cite{Ben-AmramGOW:survey} for a survey.

Linear ranking functions (\lrfs) are the simplest case. For example,
the loop
\begin{equation}\label{loop:lrf}
\while~(x\le y)~\wdo~x' \ge x+1,\ y' \le y
\end{equation}
where $(x,y)$ is the current state and $(x',y')$ is the next one, has the
\lrf $\rho(x,y)=y-x$. The existence of an \lrf for an \slc loop is
decidable in polynomial time over the reals and the
rationals~\cite{DBLP:conf/vmcai/PodelskiR04}, and is \coNP-complete
over the integers~\cite{Ben-AmramG13jv}.
However, many \slc loops have no \lrf and need more elaborate ranking
functions such as \llrfs. For example, the loop
\begin{equation}\label{loop:mlrf}
\while~(x\ge0)~\wdo~x'=x+y,\ y'=y-1
\end{equation}
has no \lrf, since $x$ may first increase. However, $y$ always decreases
until it becomes negative, and from then on $x$ decreases.
This behaviour is captured by the \llrf $\tuple{y+1,x}$, which is a
\emph{multiphase-linear ranking function} (\mlrf), a special kind of
\llrf. In general, a \mlrf is a tuple $\tuple{f_1,\ldots,f_d}$ of
linear functions, where $d$ is its \emph{depth}, such that the loop
goes through ``phases'' in which $f_1,\ldots,f_d$ decrease in turn:
$f_1$ decreases in every transition, and once $f_1$ becomes negative,
$\tuple{f_2,\dots,f_d}$ is a \mlrf for the remaining transitions.

\mlrfs were introduced as ranking templates by Leike and
Heizmann~\cite{LeikeHeizmann15}, and Ben-Amram and
Genaim~\cite{Ben-AmramG17} showed that for \slc loops they are as
powerful as general \llrfs, that the existence of a \mlrf of a given
depth is in \ptime over the rationals and \coNP-complete over the
integers, and that the depth needed is not a function of the number of
variables. The decidability of the existence of a \mlrf \emph{without}
a bound on the depth was left open, and it has remained open since,
even for \emph{affine} loops, i.e., loops whose update is an affine
transformation $\vec x'=U\vec x+\vec c$ such as~\eqref{loop:mlrf}.

In this paper we settle this problem for affine loops. Our starting point
is the characterization of \mlrfs by Ben-Amram et al.~\cite{Ben-AmramDG19}
by means of an operator $\bkwopsym$ on loops: a loop has a \mlrf of depth
$d$ iff $d$ applications of $\bkwopsym$ remove all its transitions. Our
contributions are the following.
\begin{itemize}
\item Sect.~\ref{sec:F}: A rephrasing of the iterates of $\bkwopsym$ by a decreasing sequence of
  cones of directions, the chain-start cones $C_k$, and the observation that once
  this sequence stabilizes, a single linear program decides the existence
  of a \mlrf.
\item Sect.~\ref{sec:blowup}: The identification of \emph{eigen-pairs}, i.e., directions along which the
  loop can expand indefinitely, as an obstacle to stabilization, and
  their removal by a quotient construction, which we call \emph{blowing up}, that preserves
  \mlrfs and their depth and maps affine loops to affine loops of lower
  dimension. We also show that, for a fixed number of variables, the
  blow-ups take polynomial time (Sect.~\ref{sec:blowup-complexity}).
\item Sect.~\ref{sec:stab}: A proof, using Brouwer's fixed-point theorem, that for affine loops
  eigen-pairs are the only obstacle: without them, the cones stabilize.
  This gives a decision procedure for the existence of a \mlrf, over the
  rationals, the reals and the integers, which also computes the minimal
  depth. Moreover, we show that the minimal depth of a \mlrf can be
  exponential in the bit size of the loop, even for affine loops in two
  variables (Sect.~\ref{sec:depth-bound}), and report on an
  implementation (Sect.~\ref{sec:experiments}).
\item Sect.~\ref{sec:general}: An identification of the obstacles to generalizing our results to general \slc
  loops, and a conjecture that, besides eigen-pairs, unbounded
  nondeterministic jumps are the only other one.
\end{itemize}

\paragraph{Concurrent work.}
Concurrently with and independently of this work, Zhao et
al.~\cite{ZhaoZG26}, in a paper announced on arXiv on the same day as
this one, claim that the existence of a \mlrf is
\coNP-complete for general \slc loops, using polynomial certificates
(see Sect.~\ref{sec:related}). Our approach is geometric and elementary.
It leads to an explicit procedure, based on blow-ups followed by a
single linear program, which we have implemented, and which also
computes the minimal depth.
Very recently, Karimov et al.~\cite{KarimovOW26} showed that
termination is decidable for general \slc loops over the reals. This is
a different problem, but their proof uses related techniques, developed
independently of ours (see Sect.~\ref{sec:related}).

\paragraph{Organization.}
Sect.~\ref{sec:prelim} recalls preliminaries on linear algebra,
polyhedra, \slc loops and \mlrfs.
Sect.~\ref{sec:F} recalls the operator $\bkwopsym$ and the displacement
representation, and rephrases the iterates of $\bkwopsym$ by the
chain-start cones $C_k$.
Sect.~\ref{sec:blowup} identifies eigen-pairs as an obstacle to
stabilization, introduces the blow-up, and analyzes its cost for affine
loops.
Sect.~\ref{sec:stab} proves that, for affine loops, the cones stabilize
once no eigen-pair is left, gives the decision procedure, discusses its
complexity and the minimal depth, and reports on the implementation.
Sect.~\ref{sec:general} discusses general \slc loops.
Sect.~\ref{sec:related} discusses related work, and
Sect.~\ref{sec:conclusions} concludes.

\section{Preliminaries}
\label{sec:prelim}

In this section we recall some notions from linear
algebra~\cite{Axler24} and polyhedra~\cite{Schrijver86},
and define the class of loops and the type of ranking
functions that we study~\cite{Ben-AmramG17}.

\subsection{Linear Algebra}
\label{sec:prelim:linalg}

The notions in this section
are stated over a field $\field$, which is either $\rats$ or
$\reals$. Most of the paper works over $\rats$, but some constructions
involve eigenvectors with irrational (real algebraic) components, and are
then carried out over $\reals$.

\paragraph{Vector spaces.}
The set $\field^n$ of column vectors, with componentwise addition and
multiplication by scalars of $\field$, is a \emph{vector space}. A
\emph{linear combination} of $\vec{v}_1,\ldots,\vec{v}_k\in\field^n$ is a
vector $\sum_{i=1}^k a_i\vec{v}_i$ with $a_i\in\field$.
A (linear) \emph{subspace} of $\field^n$ is a nonempty set $W\subseteq
\field^n$ that is closed under addition and under multiplication by
scalars, i.e., closed under linear combinations. For example, $\{\cvz\}$,
$\field^n$, and any line or plane through the origin are subspaces.
Note that every subspace contains $\cvz$.
The \emph{span} $\lspan\{\vec{v}_1,\ldots,\vec{v}_k\}$ is the set of all
linear combinations of $\vec{v}_1,\ldots,\vec{v}_k$. It is the smallest
subspace containing these vectors. We also write $\lineof[\field]{\vec{u}}$
for $\lspan\{\vec{u}\}=\{a\vec u\mid a\in\field\}$, the line through $\cvz$
in direction $\vec{u}$.
Vectors $\vec{v}_1,\ldots,\vec{v}_k$ are \emph{linearly independent} if
$\sum_{i=1}^k a_i\vec{v}_i=\cvz$ implies $a_1=\cdots=a_k=0$. A \emph{basis}
of a subspace $W$ is a set of linearly independent vectors whose span is
$W$. Every subspace has a basis, all its bases have the same number of
elements, called the \emph{dimension} $\dim W$, and every set of linearly
independent vectors of $W$ can be completed to a basis of $W$. The
coordinates of a vector of $W$ in a basis of $W$ are unique. If
$W'\subseteq W$ are subspaces, then $\dim W'\le\dim W$, with equality only
if $W'=W$. So a strict inclusion of subspaces lowers the dimension by at
least $1$. The \emph{unit vectors} $\vec{e}_1,\ldots,\vec{e}_n\in\field^n$
are defined by $(\vec{e}_i)_i=1$ and $(\vec{e}_i)_j=0$ for $j\ne i$, and
they form a basis of $\field^n$.

\paragraph{Linear maps.}
We identify a linear map $M:\field^n\to\field^m$ with its matrix
$M\in\field^{m\times n}$, and write $\ker M$ and $\img M$ for its kernel
and image. We use that $M$ is injective iff $\ker M=\{\cvz\}$, and the
rank--nullity theorem $n=\dim\ker M+\dim\img M$, with its consequences
that for $m=n$ the map $M$ is injective iff it is surjective iff it is
invertible, and that a linear map from a subspace into a subspace of lower
dimension is not injective.
For $M\in\field^{n\times n}$, a subspace $W$ is \emph{$M$-invariant} if
$MW\subseteq W$, and then $M|_W:W\to W$ denotes the restriction of $M$ to $W$.
Since the sum of $M$-invariant subspaces is $M$-invariant, every subspace
contains a largest $M$-invariant subspace.
The eigenvectors of $M$ for an eigenvalue $\mu$ are the nonzero vectors of
the eigenspace $\ker(M-\mu I)$, and the eigenvalues are the roots of the
characteristic polynomial $\det(M-\mu I)$. Even when $M$ has rational
entries, its eigenvalues may be irrational.

\paragraph{Quotient maps.}
Let $W\subseteq\field^n$ be a subspace of dimension $\ell$. The quotient by
$W$ ``forgets'' the position of a vector along $W$. We use it in
coordinates as follows. Complete a basis $\vec w_1,\ldots,\vec w_\ell$ of $W$ by $\vec
b_1,\ldots,\vec b_{n-\ell}$ to a basis of $\field^n$, and let $V=[\vec
b_1\cdots\vec b_{n-\ell}\,\vec w_1\cdots\vec w_\ell]$, which is
invertible. The \emph{quotient map} $\pi:\field^n\to\field^{n-\ell}$ maps
$\vec x$ to the first $n-\ell$ coordinates of $\vec z=V^{-1}\vec x$, i.e.,
it changes the basis and then drops the coordinates along $W$. This is the
abstract quotient map $\vec x\mapsto\vec x+W$~\cite[3.104]{Axler24} written
in coordinates. A different choice of the $\vec b_i$ only composes $\pi$
with an invertible linear map of $\field^{n-\ell}$, which does not affect
any of the notions used in this paper. We use the following facts repeatedly.
\begin{enumerate}[(Q1)]
\item $\pi$ is linear and surjective, and $\ker\pi=W$. Hence
  $\pi(\vec x)=\pi(\vec x')$ iff $\vec x-\vec x'\in W$, and for any set
  $S\subseteq\field^n$ we have $\pi^{-1}(\pi(S))=S+W$. In particular,
  $S=\pi^{-1}(\pi(S))$ iff $S+W=S$.
\item If $M\in\field^{n\times n}$ satisfies $MW\subseteq W$, then
  $V^{-1}MV=\left(\begin{smallmatrix}A&0\\C&D\end{smallmatrix}\right)$,
  where $A$ is $(n-\ell)\times(n-\ell)$ and $D$ is the matrix of $M|_W$.
  So $\qt{M}=A$ is the unique linear map on $\field^{n-\ell}$ with
  $\qt{M}\pi=\pi M$, called the map \emph{induced} by $M$, and the
  eigenvalues of $M$ are those of $\qt{M}$ together with those of $M|_W$.
\end{enumerate}

\paragraph{Quotients by a line.}
We mostly use the quotient by a line $W=\lineof[\field]{\vec u}$, $\vec
u\ne\cvz$. For it, we fix an index $i$ with $u_i\ne0$ and complete $\vec u$
to a basis by the unit vectors $\vec e_j$, $j\ne i$, which gives an
explicit formula for $\pi$.

\bdfn
\label{def:line-quotient}
Let $\vec u\in\field^n$, $\vec u\ne\cvz$, and fix an index $i$ with
$u_i\ne0$. The \emph{quotient map by $\lineof[\field]{\vec u}$} is
$\pi:\field^n\to\field^{n-1}$ defined by

\smallskip
\noindent
\begin{minipage}{\textwidth}
\centering
\(
\pi(\vec x)=\Bigl(x_j-\tfrac{u_j}{u_i}\,x_i\Bigr)_{j\ne i},
\)
\end{minipage}

\smallskip
\noindent
and the \emph{lifting map} $\sigma:\field^{n-1}\to\field^n$ inserts a $0$
at position $i$. A \emph{lift} of $\qt{\vec x}\in\field^{n-1}$ is any
$\vec x\in\field^n$ with $\pi(\vec x)=\qt{\vec x}$.
\edfn

In words, $\pi$ subtracts $\frac{x_i}{u_i}\vec u$ from $\vec x$, which makes
its $i$-th component $0$ and drops it. Among the lifts of
$\qt{\vec x}$, $\sigma$ picks the one whose $i$-th component is $0$.

\blem
\label{lem:line-quotient}
Let $\vec u$, $i$, $\pi$ and $\sigma$ be as in
Def.~\ref{def:line-quotient}.
\begin{enumerate}[(a)]
\item $\pi(\sigma(\qt{\vec x}))=\qt{\vec x}$ for every $\qt{\vec
  x}\in\field^{n-1}$, and every $\vec x\in\field^n$ decomposes as
$\vec x=\sigma(\pi(\vec x))+\tfrac{x_i}{u_i}\vec u$.
Thus $\pi$ is the quotient map by $\lineof[\field]{\vec u}$ defined above, for
  the basis formed by the unit vectors $\vec e_j$, $j\ne i$, and $\vec u$.
  In particular, (Q1) applies, $\ker\pi=\lineof[\field]{\vec u}$, and the set of
  lifts of $\qt{\vec x}$ is the line $\sigma(\qt{\vec x})+\lineof[\field]{\vec u}$.
\item For every set $S\subseteq\field^n$,
  $\pi(S)=\{\qt{\vec x}\mid\exists s.~\sigma(\qt{\vec x})+s\vec u\in S\}$.
\item If $M\in\field^{n\times n}$ and $M\vec u=\mu\vec u$, then the map
  $\qt{M}$ induced by $M$ is $\qt{M}=\pi M\sigma$. Explicitly,
  $\qt{M}_{jk}=M_{jk}-\frac{u_j}{u_i}M_{ik}$ for $j,k\ne i$.
\end{enumerate}
\elem

\bprf
(a) The vector $\sigma(\qt{\vec x})$ has $i$-th component $0$, so
$\pi(\sigma(\qt{\vec x}))=\qt{\vec x}$. The vector $\vec
x-\frac{x_i}{u_i}\vec u$ has $i$-th component $0$ and its other components
are those of $\pi(\vec x)$, so it equals $\sigma(\pi(\vec x))$. Hence the
coordinates of $\vec x$ in the basis $(\vec e_j)_{j\ne i},\vec u$ are
$\pi(\vec x)$ followed by $\frac{x_i}{u_i}$, and the rest follows from (Q1).
(b) By (a), the lifts of $\qt{\vec x}$ are the points $\sigma(\qt{\vec
x})+s\vec u$. (c) By (Q2), $\qt{M}\pi=\pi M$. Applying both sides to
$\sigma(\qt{\vec x})$ and using (a) gives $\qt{M}=\pi M\sigma$, so the
$k$-th column of $\qt M$ is $\pi$ applied to the $k$-th column of $M$.
\eprf

\subsection{Polyhedra}
\label{sec:prelim:poly}

A (rational) \emph{polyhedron} is a set $\poly{P}=\{\vec x\in\rats^n\mid
A\vec x\le\vec b\}$ with $A\in\rats^{m\times n}$ and $\vec b\in\rats^m$,
and a \emph{polyhedral cone} if $\vec b=\cvz$. More generally, a
\emph{convex cone} is a nonempty set that is closed under addition and
under multiplication by nonnegative scalars, and $\cone\{\vec
y_1,\ldots,\vec y_t\}$ is the convex cone of the conic combinations of
$\vec y_1,\ldots,\vec y_t$. Every polyhedron has a \emph{generator
representation} $\poly{P}=\convhull\{\vec x_1,\ldots,\vec
x_m\}+\cone\{\vec y_1,\ldots,\vec y_t\}$~\cite{Schrijver86}. If
$\poly{P}\ne\emptyset$, its \emph{recession cone} is
$\ccone(\poly{P})=\{\vec y\mid A\vec y\le\cvz\}=\cone\{\vec
y_1,\ldots,\vec y_t\}$.
We use $\ccone$ only for nonempty
polyhedra. Note that $\ccone(\poly{K})=\poly{K}$ for a cone $\poly{K}$.
The \emph{lineality space} $\lineality(\poly{K})=\poly{K}\cap(-\poly{K})$
of a convex cone $\poly{K}$ is the largest subspace contained in
$\poly{K}$, and $\poly{K}$ is \emph{pointed} if
$\lineality(\poly{K})=\{\cvz\}$. Note that $\poly{K}+W=\poly{K}$ for every
subspace $W\subseteq\lineality(\poly{K})$.
The \emph{integer hull} $\inthull{\poly{P}}$ of $\poly{P}$ is the convex
hull of $\poly{P}\cap\ints^n$. It is a polyhedron, which can be computed,
in general in exponential time~\cite[Th.~16.1]{Schrijver86}.

The \emph{projection} of $\poly{P}\subseteq\rats^n\times\rats^k$ onto
$\vec x$ is $\proj{\vec x}{\poly{P}}=\{\vec x\mid\exists\vec y.~(\vec
x,\vec y)\in\poly{P}\}$. It is a polyhedron, whose inequalities can be
computed by Fourier--Motzkin elimination~\cite{Schrijver86}. More
generally, the image $M(\poly{P})$ of a polyhedron under a linear map $M$
is a polyhedron.
In particular, by
Lem.~\ref{lem:line-quotient}(b), the image of $\poly{P}$ under the
quotient map by a line is obtained by substituting $\vec x=\sigma(\qt{\vec
x})+s\vec u$ in the constraints of $\poly{P}$ and eliminating the single
variable $s$.

All of the above, except the facts on integer hulls, also holds for
\emph{real} polyhedra, i.e., with $A$ and $\vec b$ real. We need them, with real
algebraic coefficients, only for quotients by eigenvectors with irrational
components.

\blem
\label{lem:rec-image}
Let $\poly{P}\subseteq\field^n$ be a nonempty polyhedron and
$M:\field^n\to\field^m$ a linear map. Then $M(\poly{P})$ is nonempty
and $\ccone(M(\poly{P}))=M(\ccone(\poly{P}))$.
\elem

\bprf
If $\poly{P}=\convhull\{\vec x_1,\ldots,\vec x_m\}+\cone\{\vec
y_1,\ldots,\vec y_t\}$, then, since $M$ is linear,
\[
M(\poly{P})=\convhull\{M\vec x_1,\ldots,M\vec x_m\}+\cone\{M\vec
y_1,\ldots,M\vec y_t\},
\]
whose recession cone is $\cone\{M\vec
y_1,\ldots,M\vec y_t\}=M(\ccone(\poly{P}))$.
\eprf

\subsection{Single-Path Linear-Constraint Loops}
\label{sec:prelim:slcloops}

A \emph{single-path linear-constraint} loop (\slc loop) over $n$ variables
$\vec x =(x_1,\ldots,x_n)^\trans$ is given by a system of linear constraints $A''\vec
x''\le\vec c''$ over $\vec x''=\trcv{\vec x}{\vec x'}$, where
$A''\in\rats^{q\times2n}$ and $\vec c''\in\rats^q$. Its \emph{transition
polyhedron} is denoted by $\transitions=\{\vec x''\in\rats^{2n}\mid A''\vec
x''\le\vec c''\}$, and each point  $\vec x''=\trcv{\vec x}{\vec x'}\in\transitions$ represents a
\emph{transition} from the state $\vec x$ to the state $\vec x'$. The
constraints may include a guard, i.e., constraints on $\vec x$ only, and
the states that enable a transition are those of $\proj{\vec
x}{\transitions}$. For readability, when possible, we write loops as
$\while~(\ldots)~\wdo~\ldots$, listing the guard and the update constraints. The loop
is \emph{rational} if $\vec x$ and $\vec x'$ range over $\rats^n$, and
\emph{integer} if they range over $\ints^n$ (real loops are discussed in
Rem.~\ref{rem:real-loops} below).
An \emph{affine} \slc loop has an explicit guard and an affine update:
\begin{equation}
\label{eq:slc-lin-loop}
\while~(B\vec x\le\vec b)~\wdo~\vec x'=U\vec x+\vec c,
\end{equation}
where $B\in\rats^{m\times n}$, $\vec b\in\rats^m$, $U\in\rats^{n\times n}$
and $\vec c\in\rats^n$.

\subsection{Multiphase-Linear Ranking Functions}
\label{sec:prelim:mlrf}

An affine function has the form $f(\vec x)=\vect{\rfcoeff}\vec
x+\rfcoeff_0$, with $\vect{\rfcoeff}\in\field^n$ and
$\rfcoeff_0\in\field$ (we use $\vect{a}$ for row vectors and $\vec{a}$ for
column vectors). We let $\diff{f}(\vec x'')=f(\vec x)-f(\vec x')$.

\bdfn \label{def:mlrf}
We say that
$\tuple{f_1,\dots,f_d}$ is a \mlrf (of depth $d$) for a set of transitions $T\subseteq\field^{2n}$ if for
every $\vec{x}'' \in T$ there is an index $i\in[1,d]$ such that:
\begin{alignat}{ 2 }
 \forall j \leq i \ .\   && \diff{f_j}(\vec{x}'') & \geq 1 \,, \label{eq:mlrf:1}\\[-0.5ex]
                      && f_i(\vec{x}) &\ge 0          \,, \label{eq:mlrf:2}\\[-0.5ex]
  \forall j < i \ .\                    && f_j(\vec{x}) &\le 0\,. \label{eq:mlrf:3} 
\end{alignat}
We say that $\vec{x}''$ is \emph{ranked by} $f_i$ (for the minimal such $i$).
\edfn

For $d=1$, $f_1$ is a linear ranking function (\lrf). For $d>1$, a
transition with $f_1(\vec x)\ge0$ must be ranked by $f_1$, and on the
transitions with $f_1(\vec x)<0$, $\tuple{f_2,\dots,f_d}$ is a \mlrf, which
matches the intuition of ``phases''. A \mlrf of depth $d'<d$ can be padded
to depth $d$ by appending arbitrary components, so ``of depth $d$'' and
``of depth at most $d$'' are interchangeable. The empty tuple is a \mlrf of
depth $0$ for $T$ iff $T=\emptyset$.
For \slc loops, \mlrfs have the same power as general
\llrfs~\cite{Ben-AmramG17}, which
require~\eqref{eq:mlrf:1} only for $j=i$, only
$\diff{f_j}(\vec x'')\ge0$ for $j<i$, and drop~\eqref{eq:mlrf:3}.

The decision problem \mlrfq (resp.\ \mlrfz) asks whether a given rational
(resp.\ integer) \slc loop has a \mlrf. When a bound $d$ on the depth is
part of the input, the problem is in \ptime over the rationals, where a
\mlrf of depth $d$ can also be synthesized in polynomial time, and it is
\coNP-complete over the integers~\cite{Ben-AmramG17}. The integer case
reduces to the rational one: $\transitions\cap\ints^{2n}$
has a \mlrf of depth $d$ iff the integer hull $\inthull{\transitions}$ has
one.

\begin{remark}
\label{rem:real-loops}
Allowing real loops, where $\vec x$ and $\vec x'$ range over
$\reals^n$ but the coefficients stay rational, or \mlrfs with real coefficients, makes no
difference. Indeed, a \mlrf of depth $d$ is a solution of a system of linear
constraints with rational coefficients, obtained by Farkas' lemma and
nested ranking functions~\cite{Ben-AmramG17}, and this system has a
real solution iff it has a rational one.
\end{remark}

\section{The Operator $\bkwopsym$ and the Displacement Representation}
\label{sec:F}

In this section we recall the operator $\bkwopsym$
of~\cite{Ben-AmramDG19}, which characterizes the existence of \mlrfs,
and the displacement representation of \slc loops, in which $F$
takes a simple form. Throughout the section,
$\transitions\equiv A''\vec x''\le\vec{c}''$ is an \slc loop.

\subsection{Definition of the Operator $\bkwopsym$ and Characterization of \mlrfs}
\label{sec:F:op}

For a polyhedron $\poly{S}\subseteq\rats^n$, the set of \emph{nonnegative
  functions} over $\poly{S}$, defined as
$\nonegfunc{\poly{S}}=\{(\vect{a},b)\in\rats^{n+1}\mid \forall\vec
x\in\poly{S}.~\vect{a}\vec x+b\ge0\}$,
forms a polyhedral cone~\cite[p.~112]{Schrijver86} and is generated by finitely
many rays that can be computed effectively.

\bdfn[Operator $F$~\cite{Ben-AmramDG19}]
\label{def:F}
Let the cone $\nonegfunc{\proj{\vec x}{\transitions}}$ be generated by
$(\vect a_1,b_1)$, \ldots, $(\vect a_l,b_l)$, and let $\rho_i(\vec
x)=\vect a_i\vec x+b_i$. Then

\medskip
\noindent
\begin{minipage}{\textwidth}
\centering
\(
\bkwop{\transitions}=\transitions\wedge\diff{\rho_1}(\vec x'')\le0\wedge
\cdots\wedge\diff{\rho_l}(\vec x'')\le0.
\)
\end{minipage}

\medskip
\noindent
We let $\bkwopiter{\transitions}{0}=\transitions$ and
$\bkwopiter{\transitions}{d+1}=\bkwop{\bkwopiter{\transitions}{d}}$.
\edfn

Since every nonnegative function on the enabled states $\proj{\vec
x}{\transitions}$ is a conic combination of the generators,
$\bkwop{\transitions}$ removes exactly the transitions on which some such
function strictly decreases. So it does not depend on the choice of
generators, and $\bkwopiter{\transitions}{0}\supseteq
\bkwopiter{\transitions}{1}\supseteq\cdots$ are computable polyhedra.
Note that if $\transitions\ne\emptyset$, then
$\bkwop{\transitions}=\{(\vec x,\vec x')\in\transitions\mid\vec x'-\vec
x\in\ccone(\proj{\vec x}{\transitions})\}$, i.e., $\bkwopsym$ keeps the transitions that move along a
recession direction of the enabled states.

\bthm[\cite{Ben-AmramDG19}]
\label{thm:F-mlrf}
$\transitions$ has a \mlrf of depth $d$ iff
$\bkwopiter{\transitions}{d}=\emptyset$.
\ethm

The proof of this theorem is constructive~\cite{Ben-AmramDG19}. So $\transitions$ has a
\mlrf iff $\bkwopiter{\transitions}{d}=\emptyset$ for some $d$, and the
least such $d$ is the minimal depth. This is not yet a decision procedure
for \mlrfq, since the sequence $\bkwopiter{\transitions}{d}$ need not become
empty, nor constant. If it becomes constant and nonempty, then
$\bkwopiter{\transitions}{d}$ is a recurrent set of transitions, and
$\transitions$ does not terminate~\cite{Ben-AmramDG19}.

\bexm
\label{ex:F-xyz-orig}
Consider the loop~\cite{Ben-AmramDG19}

\medskip
\noindent
\begin{minipage}{\textwidth}
\centering
\(
\while~(x_1+x_3\ge0)~\wdo~x_1'=x_1+x_2,\ x_2'=x_2+x_3,\ x_3'=x_3-1.
\)
\end{minipage}

\medskip
\noindent
Iterating $\bkwopsym$ gives the following table. For each $d$, it lists
$\bkwopiter{\transitions}{d}$, the new generators $(\vect a,b)$ of
$\nonegfunc{\proj{\vec x}{\bkwopiter{\transitions}{d}}}$, and the conditions $\diff{\rho}(\vec x'')\le0$, for
$\rho(\vec x)=\vect a\vec x+b$, that are not already implied by
$\bkwopiter{\transitions}{d}$. These conditions
define $\bkwopiter{\transitions}{d+1}$. Since $\proj{\vec
x}{\bkwopiter{\transitions}{d}}$ shrinks as $d$ grows, the set of functions that
are nonnegative on it can only increase. So the generators for row $d$ are
the new ones together with those of the previous rows.
\begin{small}
\[
\renewcommand\arraystretch{1.3}\setlength\arraycolsep{4pt}
\begin{array}{|c|l|l|l|}
\hline
d & \multicolumn{1}{c|}{\bkwopiter{\transitions}{d}}
  & \multicolumn{1}{c|}{\text{New generators } (\vect a,b)}
  & \multicolumn{1}{c|}{\text{New conditions}}\\
\hline\hline
0 & \transitions
  & ((1,0,1),0),\ ((0,0,0),1)
  & (x_1+x_3)-(x_1'+x_3')=1-x_2\le0\\
\hline
1 & \transitions\wedge x_2\ge1
  & ((0,1,0),-1)
  & x_2-x_2'=-x_3\le0\\
\hline
2 & \bkwopiter{\transitions}{1}\wedge x_3\ge0
  & ((0,0,1),0)
  & x_3-x_3'=1\le0\\
\hline
3 & \emptyset & & \\
\hline
\end{array}
\]
\end{small}By Thm.~\ref{thm:F-mlrf}, the loop has a \mlrf of minimal depth $3$, e.g.,
$\tuple{x_3+1,x_2+1,x_1}$.\eexm

\bexm
\label{ex:race-orig}
Consider the loop~\cite{LeikeHeizmann15}

\medskip
\noindent
\begin{minipage}{\textwidth}
\centering
\(
\while~(x_1\ge x_2,\ x_2\ge1)~\wdo~x_1'=2x_1,\ x_2'=3x_2.
\)
\end{minipage}

\medskip
\noindent
It terminates, since $x_2$ eventually overtakes $x_1$. Iterating
$\bkwopsym$ gives $\bkwopiter{\transitions}{k}=\transitions\wedge
x_1\ge2^kx_2$ for all $k$ (see Ex.~\ref{ex:race-disp}), which
never becomes empty, since the transition from $(2^k,1)$ is in
$\bkwopiter{\transitions}{k}$, so by Thm.~\ref{thm:F-mlrf} the loop has
no \mlrf. It never becomes constant either. We will see in
Sect.~\ref{sec:blowup} that the reason is the direction $\vec
e_1=(1,0)^\trans \in \ccone(\proj{\vec x}{\transitions})$, along which the loop can expand indefinitely.
\eexm

The next example shows that the iterates of $\bkwopsym$ may also become
constant and nonempty, in which case they form a recurrent set.

\bexm
\label{ex:F-recurrent}
Consider the loop~\cite{Ben-AmramDG19}
\[
\while~(x_1-x_2\ge1)~\wdo~x_1'=-x_1+x_2,\ x_2'=x_2-1.
\]
Iterating $\bkwopsym$ gives the following table, organized as in
Ex.~\ref{ex:F-xyz-orig}.
\begin{small}
\[
\renewcommand\arraystretch{1.3}\setlength\arraycolsep{4pt}
\begin{array}{|c|l|l|l|}
\hline
d & \multicolumn{1}{c|}{\bkwopiter{\transitions}{d}}
  & \multicolumn{1}{c|}{\text{New generators } (\vect a,b)}
  & \multicolumn{1}{c|}{\text{New conditions}}\\
\hline\hline
0 & \transitions
  & ((1,-1),-1),\ ((0,0),1)
  & 2x_1-x_2-1\le0\\
\hline
1 & \transitions\wedge x_2\ge2x_1-1
  & ((-2,1),1)
  & 2x_2-4x_1+1\le0\\
\hline
2 & \transitions\wedge 2x_1-1\le x_2\le2x_1-\frac12
  & ((2,-1),-\frac12)
  & 4x_1-2x_2-1\le0\\
\hline
3 & \transitions\wedge 4x_1-2x_2=1
  & ((-1,0),-\frac12),\ ((-2,1),\frac12)
  & \text{none}\\
\hline
4 & \bkwopiter{\transitions}{3} & & \\
\hline
\end{array}
\]
\end{small}In row $2$, the new condition together with $x_2\le2x_1-\frac12$ gives
$4x_1-2x_2=1$. In row $3$, $\proj{\vec x}{\bkwopiter{\transitions}{3}}$ is
the half-line $4x_1-2x_2=1$, $x_1\le-\frac12$, on which $x_1'=x_1-\frac12$
and $x_2'=x_2-1$. So $\diff{(2x_1-x_2)}(\vec x'')=0$ and
$\diff{(-x_1)}(\vec x'')=-\frac12$, and all conditions hold. Thus
$\bkwopiter{\transitions}{4}=\bkwopiter{\transitions}{3}\ne\emptyset$ is a
recurrent set of transitions, and the loop does not terminate. Indeed, a
state on this half-line moves to another such state, with $x_1$ decreased
by $\frac12$.
\eexm

\subsection{The Displacement Representation}
\label{sec:F:disp}

\bdfn[\cite{Ben-AmramDG19}]
\label{def:dispol}
The \emph{displacement polyhedron} of $\transitions$ is

\medskip
\noindent
\begin{minipage}{\textwidth}
\centering
\(
\distransitions=\proj{\vec x,\vec y}{\transitions\wedge\vec x'=\vec
x+\vec y}=\{(\vec x,\vec y)\mid (\vec x,\vec x+\vec y)\in\transitions\}
\subseteq\rats^{2n}.
\)
\end{minipage}
\edfn

A step of the loop from $\vec x$ chooses a \emph{displacement} $\vec y$
with $(\vec x,\vec y)\in\distransitions$ and moves to $\vec x+\vec y$. Since
$(\vec x,\vec x')\mapsto(\vec x,\vec x'-\vec x)$ is an invertible linear
map from $\transitions$ onto $\distransitions$, both represent the same
transitions. So $\transitions=\emptyset$ iff $\distransitions=\emptyset$,
and $\proj{\vec x}{\transitions}=\proj{\vec x}{\distransitions}$. The
constraints of $\distransitions$ are obtained from those of $\transitions$
in polynomial time by replacing $\vec x'$ by $\vec x+\vec y$. That is, if
$A''=(A_1\ A_2)$, where $A_1$ and $A_2$ act on $\vec x$ and $\vec x'$,
then $\distransitions\equiv\dpm\trcv{\vec{x}}{\vec{y}}\le\vec{c}''$ with
$\dpm=(A_1+A_2\ \ A_2)$. For a set of transitions
$T$, we write $\distransitions(T)$ for its displacement representation, and
we let $\dct=\ccone(\distransitions)$ when $\distransitions\ne\emptyset$.
For an affine loop~\eqref{eq:slc-lin-loop} with a nonempty guard, and
$N=U-I$,

\medskip
\noindent
\begin{minipage}{\textwidth}
\centering
\(
\distransitions=\{(\vec x,N\vec x+\vec c)\mid B\vec x\le\vec b\},\qquad
\dct=\{(\vec x,N\vec x)\mid B\vec x\le\cvz\}.
\)
\end{minipage}

\medskip
\noindent
For an affine function $\rho(\vec x)=\vect a\vec x+b$ we have
$\diff{\rho}(\vec x'')=\rho(\vec x)-\rho(\vec x+\vec y)=-\vect a\vec
y$, i.e., the decrease of $\rho$ depends only on the displacement.

\subsection{The Operator $\bkwopsym$ in the Displacement Representation}
\label{sec:F:Fdisp}

Let $\distransitions_k=\distransitions(\bkwopiter{\transitions}{k})$.
Ben-Amram et al.~\cite{Ben-AmramDG19} show that $\distransitions_k$ is the
projection onto $(\vec{x},\vec{y}_0)$ of the following polyhedron over
$\vec x,\vec y_0,\ldots,\vec y_k$:
\begin{equation}
\label{eq:dp:goal}
\dpm\trcv{\vec{x}}{\vec{y}_0} \le \vec{c}'' \ \land \ \fbox{$\dpm\trcv{\vec{y}_0}{\vec{y}_1} \le \vec{0} \land \ \dpm\trcv{\vec{y}_1}{\vec{y}_2} \le \vec{0} \ \land \ \dots \ \land\ \dpm\trcv{\vec{y}_{k-1}}{\vec{y}_{k}} \le \vec{0}$}
\end{equation}
If $\distransitions\ne\emptyset$, the constraint
$\dpm\trcv{\vec{y}_i}{\vec{y}_{i+1}}\le\vec{0}$ says that $(\vec{y}_i,\vec{y}_{i+1})\in\dct$,
since the recession cone is obtained by replacing the right-hand sides by
$\cvz$. We call a sequence $\vec y_0,\ldots,\vec y_k$ with $(\vec
y_{i-1},\vec y_i)\in\dct$ for $i=1,\ldots,k$ a \emph{chain of length $k$
in $\dct$}, started by $\vec y_0$. So the boxed part says that $\vec
y_0,\ldots,\vec y_k$ is a chain.

\bcor[\cite{Ben-AmramDG19}]
\label{cor:Rk-chain}
If $\distransitions\ne\emptyset$, then for every $k\ge0$,
\[
\distransitions_k=\{(\vec x,\vec y_0)\in\distransitions\mid \text{there is a
chain }\vec y_0,\vec y_1,\ldots,\vec y_k\text{ in }\dct\}.
\]
\ecor

So whether a transition survives $k$ applications of $\bkwopsym$ depends
only on its displacement, and only through $\dct$.

\bdfn[Chain-start cones]
\label{def:chain-start-cones}
Let $\distransitions\ne\emptyset$.
For $k\ge0$, the \emph{$k$-th chain-start cone} of $\transitions$ is
$C_k=\{\vec y_0\mid\text{there is a chain }\vec y_0,\vec y_1,\ldots,\vec
y_k\text{ in }\dct\}.
$
\edfn

$C_k$ is the projection onto $\vec y_0$ of the boxed cone
in~\eqref{eq:dp:goal}, so it is a polyhedral cone. We have $C_0=\rats^n$
and $C_1=G$, where $G=\proj{\vec x}{\dct}=\ccone(\proj{\vec
x}{\distransitions})$ by Lem.~\ref{lem:rec-image}, i.e., $G$ is the
recession cone of the enabled states (so $\bkwopsym$ keeps the transitions whose
displacement is in $G$). Moreover, $C_0\supseteq C_1\supseteq\cdots$, and
\begin{equation}
\label{eq:Ck-rec}
C_{k+1}=\{\vec v\mid\exists\vec w\in C_k.~(\vec v,\vec w)\in\dct\}.
\end{equation}
By Cor.~\ref{cor:Rk-chain}, a transition is in
$\distransitions_k$ iff its displacement is in $C_k$:
\begin{equation}
\label{eq:Rk-cones}
\distransitions_k=\distransitions\cap(\rats^n\times C_k)\qquad(k\ge0).
\end{equation}
So the sequence $\distransitions_k$ is driven by the cones $C_k$.

\bcor
\label{cor:stab}
If $C_k=C_{k+1}$ for some $k$, then $C_j=C_k$ for all $j\ge k$. In this
case, $\transitions$ has a \mlrf iff $\distransitions\cap(\rats^n\times
C_k)=\emptyset$.
\ecor

\bprf
By~\eqref{eq:Ck-rec}, $C_{k+1}=C_k$ implies $C_{k+2}=C_{k+1}$, and so on.
So the cones $C_j$ are constant for $j\ge k$, and we conclude
by~\eqref{eq:Rk-cones} and Thm.~\ref{thm:F-mlrf}.
\eprf

If $\transitions$ has a \mlrf, its minimal depth is the least $d\le k$ with
$\distransitions_d=\emptyset$, and $d<k$ is possible since
$\distransitions_d$ may become empty before the cones stabilize.

For affine loops the chains are forced: $(\vec v,\vec w)\in\dct$ iff
$B\vec v\le\cvz$ and $\vec w=N\vec v$. So the chain started by $\vec v$ is
$\vec v,N\vec v,N^2\vec v,\ldots$, and
\begin{equation}
\label{eq:Ak-affine}
C_k=\{\vec v\mid BN^j\vec v\le\cvz\ \text{for all}\ 0\le j<k\},
\end{equation}
i.e., $C_k=\{\vec v\mid N^j\vec v\in G\ \text{for all}\ 0\le j<k\}$, where
$G=\{\vec v\mid B\vec v\le\cvz\}$.
The transitions of an affine loop in the displacement representation are
the pairs $(\vec x,N\vec x+\vec c)$ with $B\vec x\le\vec b$, since the
displacement is $U\vec x+\vec c-\vec x = (U-I)\vec x + \vec c$.

\bexm
\label{ex:F-xyz}
We revisit the loop of Ex.~\ref{ex:F-xyz-orig} in the displacement
representation. Here $B=(-1\ 0\ -1)$, $\vec b=(0)^\trans$, $\vec c=(0,0,-1)^\trans$, and

\smallskip
\noindent
\begin{minipage}{\textwidth}
\centering
\(
N=U-I=\matenv{0&1&0\\0&0&1\\0&0&0},\qquad \vec y=N\vec x+\vec
c=(x_2,x_3,-1)^\trans,
\)
\end{minipage}

\smallskip
\noindent
where $\vec y$ is the displacement of the transition from $\vec x$. Thus $N\vec y=(x_3,-1,0)^\trans$ and $N^2\vec y=(-1,0,0)^\trans$. The
conditions $BN^j\vec y\le0$ of~\eqref{eq:Ak-affine} are
$x_2\ge1$ for $j=0$, $x_3\ge0$ for $j=1$, and $1\le0$ for $j=2$. Hence,
by~\eqref{eq:Rk-cones}, $\distransitions_1=\distransitions\wedge x_2\ge1$,
$\distransitions_2=\distransitions\wedge x_2\ge1\wedge x_3\ge0$, and
$\distransitions_3=\emptyset$. This agrees with
Ex.~\ref{ex:F-xyz-orig}, but now each step is a matrix-vector product,
and there is no need to compute the enabled states and the generators of
their nonnegative functions.
\eexm

\bexm
\label{ex:race-disp}
We revisit the loop of Ex.~\ref{ex:race-orig} in the displacement
representation. Here 

\smallskip
\noindent
\begin{minipage}{\textwidth}
\centering
\(
B=\matenv{-1&1\\0&-1},\quad \vec b=\matenv{0\\-1},\quad 
N=U-I=\matenv{1&0\\0&2},\quad \vec y=N\vec x=\matenv{x_1\\2x_2},
\)
\end{minipage}

\smallskip
\noindent
and $\vec c=\cvz$, where $\vec y$ is the displacement of the transition from $\vec x$. Thus $N^j\vec y=(x_1,2^{j+1}x_2)^\trans$, and the condition $BN^j\vec
y\le\cvz$ of~\eqref{eq:Ak-affine} is $x_1\ge2^{j+1}x_2$ and
$x_2\ge0$. The second inequality is implied by the guard, and the
conditions for $j<k$ are all implied by the one for $j=k-1$. Hence,
by~\eqref{eq:Rk-cones},
for $k\ge0$ we have $\distransitions_k=\distransitions\wedge x_1\ge2^kx_2$,
which is the formula in Ex.~\ref{ex:race-orig}.
Similarly, \eqref{eq:Ak-affine} gives the strictly decreasing cones
$C_k=\{\vec x\mid x_1\ge2^{k-1}x_2,\ x_2\ge0\}$ for $k\ge1$.
\eexm

\section{Blowing Up Eigen-Pairs}
\label{sec:blowup}

By Thm.~\ref{thm:F-mlrf} and Cor.~\ref{cor:stab}, \mlrfq is decidable
whenever it is guaranteed that the cones $C_k$ stabilize. We identify an obstacle to this, the
\emph{eigen-pairs}, which for affine loops is the only one
(Sect.~\ref{sec:stab}), and eliminate it by \emph{blowing up}, without
affecting the existence or the depth of \mlrfs. Throughout the section, $\transitions$ is an \slc loop
with $\distransitions\ne\emptyset$, and $G=C_1=\proj{\vec
x}{\dct}=\ccone(\proj{\vec x}{\distransitions})$ is the recession cone of
the enabled states~(Sect.~\ref{sec:F:Fdisp}), so $(\vec v,\vec
w)\in\dct$ implies $\vec v\in G$.

\subsection{Eigen-Pairs as the Obstacle}
\label{sec:blowup:obstacle}

\bdfn
\label{def:eigen}
An \emph{eigen-pair} of $\dct$ is a pair $(\vec u,\lambda\vec u)\in\dct$
with $\vec u\ne\cvz$ and $\lambda>0$.
\edfn

Since $\dct$ is a cone, an eigen-pair gives the infinite chain $\vec
u,\lambda\vec u,\lambda^2\vec u,\ldots$ of nonzero vectors, so $\vec u$
starts chains of every length. For an affine loop, $\dct=\{(\vec x,N\vec
x)\mid\vec x\in G\}$, so $(\vec u,\lambda\vec u)$ is an eigen-pair iff
$\vec u\in G$ is an eigenvector of $U$ with eigenvalue $\mu=1+\lambda>1$.
Intuitively, the loop can then expand along $\vec u$ indefinitely: $\vec
x+t\vec u$ is enabled for all $t\ge0$, and its displacement has a $\vec
u$-component $t\lambda$ that grows with $t$.
Eigen-pairs may prevent the sequence $\distransitions_k$ from ever
stabilizing,
even for terminating loops. We will see in
Sect.~\ref{sec:stab} that, for affine loops, they are the only obstacle,
and that the case $\lambda=0$, which Def.~\ref{def:eigen} excludes,
is harmless. For general \slc loops this is not clear, see
Sect.~\ref{sec:general}.

\bexm
\label{ex:race}
For the terminating loop of Examples~\ref{ex:race-orig}
and~\ref{ex:race-disp},

\medskip
\noindent
\begin{minipage}{\textwidth}
\centering
\(
\while~(x_1\ge x_2,\ x_2\ge1)~\wdo~x_1'=2x_1,\ x_2'=3x_2,
\)
\end{minipage}

\medskip
\noindent
the sets $\distransitions_k=\distransitions\wedge x_1\ge2^kx_2$ strictly
decrease and are never empty, and the cones $C_k$ of Ex.~\ref{ex:race-disp}
never stabilize. Here $N=\mathrm{diag}(1,2)$, $G=\{\vec x\mid
x_1\ge x_2\ge0\}$, and $(\vec e_1,\vec e_1)\in\dct$ is an eigen-pair with
$\lambda=1$. It is what keeps $\distransitions_k$ nonempty: for an enabled
state $\vec x$, the state $\vec x+t\vec e_1$ is also enabled, and its
displacement $(x_1+t,2x_2)^\trans$ starts the chain $\vec
y_i=(x_1+t,2^{i+1}x_2)^\trans$, which stays in $G$ for $k$ steps iff
$x_1+t\ge2^kx_2$. However, no transition starts an infinite chain, since
$x_2\ge1$, and a larger $k$ requires a larger $t$. The infinite chain $\vec
e_1,\vec e_1,\ldots$ is only approached as $t\to\infty$, and it is not the
displacement of any transition.
\eexm

\bexm
\label{ex:bra06}
Eigen-pairs may be irrational, even for rational loops. Consider the loop,
due to Braverman~\cite{Braverman06},

\medskip
\noindent
\begin{minipage}{\textwidth}
\centering
\(
\while~(4x_1+x_2\ge1)~\wdo~x_1'=-2x_1+4x_2,\ x_2'=4x_1.
\)
\end{minipage}

\medskip
\noindent
Here $N=\left(\begin{smallmatrix}-3&4\\4&-1\end{smallmatrix}\right)$ has the
eigenvalues $-2\pm\sqrt{17}$, and $G=\{\vec x\mid 4x_1+x_2\ge0\}$. The
eigenvector $\vec u=(-1+\sqrt{17},4)^\trans$ of $\lambda=-2+\sqrt{17}>0$ is
in $G$, so $(\vec u,\lambda\vec u)$ is an eigen-pair. Over the reals the loop does not terminate, since $r\vec u$
satisfies the guard for large $r$ and is mapped to $(1+\lambda)r\vec u$.
Over the rationals it terminates~\cite{Braverman06}, since $\lineof{\vec u}$
has no rational point other than $\cvz$, and every other direction
eventually leaves $G$. Thus the cones $C_k$ strictly
decrease, and over $\reals$ their intersection is the irrational ray of $\vec u$.
Moreover, $\distransitions_k\ne\emptyset$ for all $k$, since for large $r$
the real point $(r\vec u,\lambda r\vec u)$ satisfies its rational
constraints, which therefore also have a rational solution. So
this terminating rational loop has no \mlrf, and only an irrational
eigen-pair explains why the sequence does not stabilize.
\eexm

\subsection{The Blow-Up}
\label{sec:blowup:def}

Let $(\vec u,\lambda\vec u)\in\dct$ be an eigen-pair. Blowing up along
$\vec u$ forgets the position of states and of displacements along
$\lineof{\vec u}$. Let $\pi:\reals^n\to\reals^{n-1}$ be the quotient map by
$\lineof{\vec u}$ of Def.~\ref{def:line-quotient}, with lifting map
$\sigma$, and let $L(\vec x,\vec y)=(\pi(\vec x),\pi(\vec y))$. Since
$\vec u$ may have irrational components, from now on we regard
$\distransitions$ and $\dct$, and their blow-ups, as real polyhedra, i.e.,
their points and coefficients may be
irrational. Def.~\ref{def:chain-start-cones}, \eqref{eq:Ck-rec},
\eqref{eq:Rk-cones} and the first part of Cor.~\ref{cor:stab} still hold.

\bdfn
\label{def:blowup}
The \emph{blow-up} of $\distransitions$ along $\vec u$ is

\medskip
\noindent
\begin{minipage}{\textwidth}
\centering
\(
\qt{\distransitions}=L(\distransitions)=\{(\qt{\vec x},\qt{\vec y})\mid
\exists s,t.~(\sigma(\qt{\vec x})+s\vec u,\ \sigma(\qt{\vec y})+t\vec
u)\in\distransitions\}\subseteq\reals^{2(n-1)}.
\)
\end{minipage}
\edfn

By Sect.~\ref{sec:prelim:poly} and Lem.~\ref{lem:rec-image}, $\qt{\distransitions}$ is a nonempty
polyhedron, obtained by substituting $\vec x=\sigma(\qt{\vec x})+s\vec u$
and $\vec y=\sigma(\qt{\vec y})+t\vec u$ in the constraints of
$\distransitions$ and eliminating $s$ and $t$. So it is the displacement
polyhedron of an \slc loop over $n-1$ variables, and
$\qt{\dct}=\ccone(\qt{\distransitions})=L(\dct)$. Its coefficients may be
irrational, and we define $\qt{\distransitions}_k$ by the chain condition
of Cor.~\ref{cor:Rk-chain}, which agrees with Sect.~\ref{sec:F} for a
rational $\vec u$ and loop. We use Thm.~\ref{thm:F-mlrf} only for the original
loop, whose $\distransitions_d$ is rational, so it has a real point iff it
has a rational one. We return to this point in
Rem.~\ref{rem:irrational-blowup}.

The blow-up over-approximates the loop: $L$ maps each transition $(\vec
x,\vec y)\in\distransitions$ to the transition $(\pi(\vec x),\pi(\vec
y))\in\qt{\distransitions}$, which leads from $\pi(\vec x)$ to $\pi(\vec
x)+\pi(\vec y)=\pi(\vec x+\vec y)$, since $\pi$ is linear. So if $\tuple{\rho_1,\ldots,\rho_d}$ is a \mlrf for the
blow-up, then $\tuple{\rho_1\circ\pi,\ldots,\rho_d\circ\pi}$ is one for
$\transitions$, possibly with real coefficients, which is enough by
Rem.~\ref{rem:real-loops}. The main result of this section is the
converse: if $\transitions$ has a \mlrf of depth $d$, then so does its
blow-up, in the sense that $\qt{\distransitions}_d=\emptyset$. Intuitively,
since the loop can move freely along $\vec u$, this direction is never
needed for ranking. By Thm.~\ref{thm:F-mlrf}, we must show that
$\distransitions_d=\emptyset$ implies $\qt{\distransitions}_d=\emptyset$, and
we show both directions.

\begin{remark}
\label{rem:compose-affine}
Each $\rho_j\circ\pi$ is again an affine function. Indeed, $\pi$ is linear,
so it is given by an $(n-1)\times n$ matrix $P$ with $\pi(\vec x)=P\vec x$.
Let $\rho_j(\qt{\vec x})=\vect a'\cdot\qt{\vec x}+b$, where $\vect
a'\in\reals^{n-1}$ is the coefficient vector of $\rho_j$ in the blown-up
space. Then
\[
(\rho_j\circ\pi)(\vec x)=\vect a'\cdot(P\vec x)+b=(\vect a'P)\cdot\vec
x+b,
\]
i.e., the coefficients of $\rho_j\circ\pi$ are the row vector $\vect a'P\in\reals^n$, and the constant $b$ is unchanged. Since $P\vec u=\cvz$,
we have $(\vect a'P)\cdot\vec u=0$, so $\rho_j\circ\pi$ is constant
along $\vec u$. If $\vec u$ has irrational components, then so may
$\vect a'P$, and $\tuple{\rho_1\circ\pi,\ldots,\rho_d\circ\pi}$ is a
\mlrf with real coefficients. By Rem.~\ref{rem:real-loops}, $\transitions$ then also has a \mlrf of depth
$d$ with rational coefficients.
\end{remark}

Let $C_k$ and $\qt{C}_k$ be the chain-start cones
of $\distransitions$ and $\qt{\distransitions}$. By~\eqref{eq:Rk-cones}, it is 
enough to show that the loop has a transition whose displacement is in $C_d$ iff its
blow-up has one whose displacement is in $\qt{C}_d$. We first prove two
auxiliary lemmas on the cones, and then the main result
(Thm.~\ref{thm:blowup}).

\blem
\label{lem:push}
For every $k\ge0$, $\vec a+t\vec u\in C_k$ for all $\vec a\in C_k$ and
$t\ge0$.
\elem

\bprf
$C_k$ is a convex cone, and $\vec u\in C_k$, since $\vec u,\lambda\vec
u,\lambda^2\vec u,\ldots$ is a chain in $\dct$.
\eprf

\blem
\label{lem:pi-cones}
$\pi(C_k)=\qt{C}_k$ for every $k\ge0$.
\elem

\bprf
Applying $L$ to a chain in $\dct$ gives a chain in $L(\dct)=\qt{\dct}$, so
$\pi(C_k)\subseteq\qt{C}_k$. We show $\qt{C}_k\subseteq\pi(C_k)$ by
induction on $k$. For $k=0$, $\qt{C}_0=\reals^{n-1}=\pi(C_0)$, since $\pi$
is surjective. Let $\qt{\vec v}\in\qt{C}_{k+1}$, i.e., $(\qt{\vec
v},\qt{\vec w})\in\qt{\dct}$ for some $\qt{\vec w}\in\qt{C}_k$. Since
$\qt{\dct}=L(\dct)$, there is $(\vec p,\vec q)\in\dct$ with $\pi(\vec
p)=\qt{\vec v}$ and $\pi(\vec q)=\qt{\vec w}$, and by the induction
hypothesis there is $\vec a\in C_k$ with $\pi(\vec a)=\qt{\vec w}$. By
(Q1), $\vec q=\vec a+s\vec u$ for some scalar $s$, which may be negative.
We push the link along the eigen-pair: for $t\ge0$, the pair $(\vec
p,\vec q)+t(\vec u,\lambda\vec u)=(\vec p+t\vec u,\vec a+(s+\lambda t)\vec
u)$ is in $\dct$, since $\dct$ is a convex cone, and it is still a lift of
$(\qt{\vec v},\qt{\vec w})$, since $\pi(\vec u)=\cvz$. Since $\lambda>0$, we can choose $t\ge0$ with
$s+\lambda t\ge0$, and then its end $\vec a+(s+\lambda t)\vec u$ is in $C_k$
by Lem.~\ref{lem:push}, since $\vec a\in C_k$.
Hence $\vec p+t\vec u\in C_{k+1}$, and $\qt{\vec v}=\pi(\vec p+t\vec
u)\in\pi(C_{k+1})$.
\eprf

\bexm
\label{ex:race-lift}
Consider again the loop of Ex.~\ref{ex:race}, and blow it up along
$\vec u=\vec e_1$ (with $\lambda=1$). Its displacement polyhedron is
\[
\distransitions=\{(\vec x,\vec y)\mid x_1\ge x_2,\ x_2\ge1,\ y_1=x_1,\
y_2=2x_2\}.
\]
Here $\pi(\vec x)=x_2$ and $\sigma(z)=(0,z)^\trans$, so the blow-up keeps
only $x_2$. It is a loop over a single variable. By
Def.~\ref{def:blowup},
\begin{align*}
\qt{\distransitions}&=\{(z,w)\mid\exists s,t.~((s,z),(t,w))\in
\distransitions\}\\
&=\{(z,w)\mid\exists s.~s\ge z,\ z\ge1,\ w=2z\}
=\{(z,w)\mid z\ge1,\ w=2z\}.
\end{align*}
This is the displacement polyhedron of the loop
$\while~(z\ge1)~\wdo~z'=3z$. Its recession cone is
$\qt{\dct}=\{(z,2z)\mid z\ge0\}$, so the chains in $\qt{\dct}$ are
$z,2z,4z,\ldots$ with $z\ge0$, and $\qt{C}_k=\{z\in\reals\mid
z\ge0\}$ for all $k\ge1$. On the other hand, for $k\ge1$ we have
$C_k=\{\vec x\mid x_1\ge2^{k-1}x_2,\ x_2\ge0\}$
(Ex.~\ref{ex:race-disp}), and indeed $\pi(C_k)=\qt{C}_k$.
\eexm

\bthm
\label{thm:blowup}
Let $(\vec u,\lambda\vec u)\in\dct$ be an eigen-pair,
and let $\qt{\distransitions}$ be the blow-up of $\distransitions$ along
$\vec u$. Then, for every $d\ge0$, $\distransitions_d=\emptyset$ iff
$\qt{\distransitions}_d=\emptyset$. Consequently, $\transitions$ has a
\mlrf of depth $d$ iff $\qt{\distransitions}_d=\emptyset$.
\ethm

\bprf
If $(\vec x,\vec y)\in\distransitions_d$, then $L(\vec x,\vec
y)\in\qt{\distransitions}$ and $\pi(\vec y)\in\pi(C_d)=\qt{C}_d$ by
Lem.~\ref{lem:pi-cones}, so $L(\vec x,\vec y)\in\qt{\distransitions}_d$.
Conversely, let $(\qt{\vec x},\qt{\vec y})\in\qt{\distransitions}_d$. Take
$(\vec x,\vec y)\in\distransitions$ with $L(\vec x,\vec y)=(\qt{\vec
x},\qt{\vec y})$. By Lem.~\ref{lem:pi-cones}, there is $\vec a\in C_d$ with
$\pi(\vec a)=\qt{\vec y}$. Then $\vec y=\vec a+r\vec u$ for some $r$, and,
since $(\vec u,\lambda\vec u)\in\dct=\ccone(\distransitions)$, for $t\ge0$
the pushed transition $(\vec x+t\vec u,\vec a+(r+\lambda t)\vec u)$ is in
$\distransitions$. Choosing $t\ge0$ with $r+\lambda t\ge0$, its
displacement is in $C_d$ by Lem.~\ref{lem:push}, so it is in
$\distransitions_d$. The second part follows from
Thm.~\ref{thm:F-mlrf}.
\eprf

In both proofs above, a lift is off only along $\vec u$, and $\lambda>0$
lets us push it forward along $\vec u$: adding $t(\vec u,\lambda\vec u)$
moves the end of a link, or the displacement of a transition, by $\lambda
t\vec u$, without changing its quotient. For a pair
$(\vec u,\cvz)\in\dct$ with $\vec u\ne\cvz$, i.e., $\lambda=0$, which
Def.~\ref{def:eigen} excludes, the end does
not move, and the theorem fails: the loop $\while~(x\ge0)~\wdo~x'=x-1$ has
the \lrf $x$, and $(1,0)\in\dct$, but blowing up along $\vec u=1$ gives the
loop over $0$ variables, which has no \mlrf (see below). We will see in
Sect.~\ref{sec:stab} that such directions do no harm for affine loops,
so there is no need to eliminate them.

The first part of Thm.~\ref{thm:blowup} needs no rationality, so we can
blow up repeatedly. Each one removes a variable, so after at most $n$
blow-ups we reach a loop whose $\dct$ has no eigen-pair. If all $n$
variables are blown up, we get a loop over $0$ variables whose
only transition is $((){,}())$, every $\qt{\distransitions}_d$ is nonempty,
and $\transitions$ has no \mlrf.

\begin{remark}
\label{rem:irrational-blowup}
When $\vec u$ is irrational, the blow-up may have irrational coefficients,
so, strictly speaking, it is not an \slc loop in the sense of
Sect.~\ref{sec:prelim:slcloops}, where the coefficients are rational, and
we have not defined \mlrfs for it. This is harmless, since all we use is
its displacement polyhedron $\qt{\distransitions}$, which is a real
polyhedron, and the sets $\qt{\distransitions}_k$, defined by the chain
condition, while Thm.~\ref{thm:F-mlrf} is applied only to the original
loop. So, when we say that blowing up preserves the existence and the
depth of \mlrfs, we mean that $\distransitions_d=\emptyset$ iff
$\qt{\distransitions}_d=\emptyset$ (Thm.~\ref{thm:blowup}). Likewise, we
still call the blow-up of an affine loop affine
(Sect.~\ref{sec:blowup:affine}). We could define \slc loops over $\reals$,
with real coefficients, from the beginning, and the results of
Sects.~\ref{sec:prelim} and~\ref{sec:F} would carry over, but we prefer to
keep the presentation over $\rats$, the usual setting, and to use real
coefficients only where blow-ups require them.
\end{remark}

\begin{remark}
\label{rem:blowup-termination}
Blowing up preserves the existence and the depth of \mlrfs, but not
termination. If the sets $\qt{\distransitions}_d$ of a blow-up become
constant and nonempty, it does not terminate (Sect.~\ref{sec:F:op}), but
$\transitions$ may terminate. E.g.,
the loop of Ex.~\ref{ex:omega} terminates, but after two
blow-ups it becomes $\while~(\mathit{true})~\wdo~s'=s-1$.
\end{remark}

\subsection{Blowing Up Affine Loops}
\label{sec:blowup:affine}

For affine loops, the blow-up is again an affine loop and can be
written explicitly.

\blem
\label{lem:blowup-affine}
Let $\transitions$ be the affine loop~\eqref{eq:slc-lin-loop} with guard
$\poly{P}=\{\vec x\mid B\vec x\le\vec b\}\ne\emptyset$, let $(\vec
u,\lambda\vec u)\in\dct$ be an eigen-pair, i.e., $\cvz\ne\vec u\in G$ and
$U\vec u=\mu\vec u$ with $\mu=1+\lambda>1$, and let $\pi,\sigma,i$ be as
in Def.~\ref{def:line-quotient}. Then the
blow-up along $\vec u$ of the displacement polyhedron $\distransitions$ of
$\transitions$ is the displacement polyhedron of the following affine loop

\smallskip
\noindent
\begin{minipage}{\textwidth}
\centering
\(
\while~(\qt{\vec x}\in\qt{\poly{P}})~\wdo~\qt{\vec x}'=\qt{U}\qt{\vec
x}+\pi(\vec c),
\)
\end{minipage}

\smallskip
\noindent
over $n-1$ variables, where $\qt{U}=\pi U\sigma$ is the map induced by $U$ (see Lem.~\ref{lem:line-quotient}(c)) and $\qt{\poly{P}}=\pi(\poly{P})=\{\qt{\vec
x}\mid \exists s.~B(\sigma(\qt{\vec x})+s\vec u)\le\vec b\}$.
\elem

\bprf
The transitions of $\distransitions$ are the pairs $(\vec x,N\vec x+\vec
c)$ with $\vec x\in\poly{P}$, so $L(\distransitions)=\{(\pi(\vec
x),\pi(N\vec x+\vec c))\mid\vec x\in\poly{P}\}$. Since $\pi U=\qt{U}\pi$
by (Q2), we have $\pi N=\pi U-\pi I=\qt{U}\pi-I\pi=(\qt{U}-I)\pi$ (the
first $I$ is the identity on $\reals^n$, the others on $\reals^{n-1}$).
So, with $\qt{\vec x}=\pi(\vec x)$, the transition $(\qt{\vec x},\pi(N\vec
x+\vec c))$ of $L(\distransitions)$ leads from $\qt{\vec x}$ to

\medskip
\noindent
\begin{minipage}{\textwidth}
\centering
\(
\qt{\vec x}+\pi(N\vec x+\vec c)=\qt{\vec x}+\pi(N\vec x)+\pi(\vec
c)=\qt{\vec x}+(\qt{U}-I)\qt{\vec x}+\pi(\vec c)=\qt{U}\qt{\vec x}+\pi(\vec c),
\)
\end{minipage}

\medskip
\noindent
which is the update of the stated loop, and depends on $\vec x$ only
through $\qt{\vec x}$. As $\vec x$ ranges
over $\poly{P}$, $\qt{\vec x}$ ranges over $\pi(\poly{P})$, which is described
by Lem.~\ref{lem:line-quotient}(b).
\eprf

So blowing up removes one variable: the combinations
$x_j-\frac{u_j}{u_i}x_i$ become the new variables, their update is
read off from $U$, and the guard is projected along $\vec u$. Thus $x_i$
disappears, but its effect on the others is kept through the
subtraction, and only the position along $\vec u$ is lost. By (Q2),
$\qt{U}$ has no new eigenvalues.

\begin{remark}
\label{rem:blowup-basis}
The blow-up can also be seen as a change of basis followed by a projection.
Let $V$ be an invertible matrix whose last column is $\vec u$, and change
variables to $\vec z=V^{-1}\vec x$. This gives an equivalent loop, with
guard $BV\vec z\le\vec b$ and update $\vec z'=(V^{-1}UV)\vec z+V^{-1}\vec
c$, which has \mlrfs of exactly the same depths. Since $U\vec u=\mu\vec u$,
the last column of $V^{-1}UV$ is $V^{-1}U\vec u=\mu\vec e_n$, i.e., $V^{-1}UV$ has the block form of (Q2) for $W=\lineof{\vec u}$, so the update
of $z_1,\ldots,z_{n-1}$ does not depend on $z_n$, the coordinate along $\vec
u$. The blow-up is obtained by dropping $z_n$, i.e., by keeping the update
of $z_1,\ldots,z_{n-1}$ and eliminating $z_n$ from the guard. The change of
basis alone does not simplify anything. The essential step is the
projection, and Thm.~\ref{thm:blowup} states that it does not change the
minimal depth. The maps $\pi$ and $\sigma$ of Def.~\ref{def:line-quotient}
correspond to the basis formed by the unit vectors $\vec e_j$, $j\ne i$,
and $\vec u$, see Lem.~\ref{lem:line-quotient}(a). For general \slc loops the same view applies, with $z_n$ eliminated
from both the state and the displacement.
\end{remark}

\bexm
\label{ex:blowup1}
Consider the loop
\[
\while~(x_1\ge0,\ x_2\ge0)~\wdo~x_1'=x_1-1,\ x_2'=2x_2+x_1.
\]
Here
\[
U=\matenv{1&0\\1&2},\qquad \vec c=\matenv{-1\\0},\qquad
G=\{\vec x\mid x_1\ge0,\ x_2\ge0\},
\]
and $\vec u=\vec e_2\in G$ satisfies $U\vec u=2\vec u$, i.e., $(\vec
u,\vec u)\in\dct$ is an eigen-pair with $\lambda=1$. Taking $i=2$,
Lem.~\ref{lem:blowup-affine} gives
\[
\pi(x_1,x_2)=x_1,\quad \sigma(x_1)=(x_1,0)^\trans,\quad \qt{U}=U_{11}=1,\quad
\pi(\vec c)=-1,
\]
and
\[
\qt{\poly{P}}=\{x_1\mid\exists s.~x_1\ge0,\ s\ge0\}=\{x_1\mid x_1\ge0\}.
\]
So the blow-up is $\while~(x_1\ge0)~\wdo~x_1'=x_1-1$, which has the \lrf
$x_1$. By Thm.~\ref{thm:blowup}, the original loop has a \mlrf of
depth $1$, and indeed $x_1$ is an \lrf for it. The forgotten variable $x_2$
depends on $x_1$, but $x_1$ does not depend on $x_2$, so forgetting $x_2$
loses nothing that is needed for ranking.
\eexm

\bexm
\label{ex:blowup2}
Consider the loop

\medskip
\noindent
\begin{minipage}{\textwidth}
\centering
\(
\while~(x_2\ge x_1,\ x_1\ge0)~\wdo~x_1'=2x_1,\ x_2'=x_1+x_2-1,
\)
\end{minipage}

\medskip
\noindent
in which neither variable is an \lrf. The vector $\vec
u=(1,1)^\trans\in G$ satisfies $U\vec u=2\vec u$, so $(\vec u,\vec u)$ is an
eigen-pair. Taking $i=1$, Lem.~\ref{lem:blowup-affine} gives
$\pi(x_1,x_2)=x_2-x_1$, $\qt{U}=U_{22}-U_{12}=1$, $\pi(\vec c)=-1$, and
$\qt{\poly{P}}=\{z\mid\exists s.~z\ge0,\ s\ge0\}=\{z\mid z\ge0\}$. So the
blow-up is $\while~(z\ge0)~\wdo~z'=z-1$, with the \lrf $z$. Pulled back
through $\pi$, this is $x_2-x_1$, an \lrf for the original loop. The
blow-up has found the combination of the variables that is not affected by
$\vec u$.
\eexm

\bexm
\label{ex:race-blowup}
For the loop of Ex.~\ref{ex:race}, blowing up along $\vec e_1$ (with $i=1$)
gives $\pi(x_1,x_2)=x_2$, $\qt{U}=U_{22}=3$, and $\qt{\poly{P}}=\{x_2\mid
\exists s.~s\ge x_2,\ x_2\ge1\}=\{x_2\mid x_2\ge1\}$, i.e., the loop
$\while~(x_2\ge1)~\wdo~x_2'=3x_2$. It has the eigen-pair $(1,2)$, and
blowing it up leaves the loop over $0$ variables, so the original loop has
no \mlrf.
\eexm

Repeating Lem.~\ref{lem:blowup-affine} until no eigen-pair is left gives,
after at most $n$ blow-ups, an affine loop without eigen-pairs whose sets
$\qt{\distransitions}_d$ are empty for exactly the same $d$ as those of the
original loop.
Its coefficients are real algebraic, and
rational when all eigenvalues used are rational and each $\vec u$ is rational.

\bexm
\label{ex:bra06-blowup}
For Braverman's loop of Ex.~\ref{ex:bra06}, $U=\left(\begin{smallmatrix}-2&4\\4&0\end{smallmatrix}\right)$,
$\vec c=\cvz$, and the eigen-pair has the direction $\vec
u=(-1+\sqrt{17},4)^\trans$ with $\mu=-1+\sqrt{17}$. Taking $i=2$,
Lem.~\ref{lem:blowup-affine} gives $\pi(x_1,x_2)=x_1-\frac{\sqrt{17}-1}{4}x_2$,
$\qt{U}=U_{11}-\frac{u_1}{u_2}U_{21}=-1-\sqrt{17}$, and
$\qt{\poly{P}}=\{z\mid\exists s.~4z+4\sqrt{17}\,s\ge1\}=\reals$. So the
blow-up is $\while~(\mathit{true})~\wdo~z'=-(1+\sqrt{17})z$, with
irrational coefficients, and $\qt{U}$ has the other eigenvalue of $U$, as
(Q2) predicts. It has no eigen-pair, its chain-start cones are
$\qt{C}_k=\reals$, so they stabilize immediately, unlike those of the
original loop, and $\qt{\distransitions}_d=\qt{\distransitions}\ne\emptyset$
for all $d$. So the original loop has no \mlrf, as we saw in
Ex.~\ref{ex:bra06}.
\eexm

\subsection{The Cost of Blow-Ups}
\label{sec:blowup-complexity}

We sketch the cost of repeating Lem.~\ref{lem:blowup-affine} until no
eigen-pair is left, which is Step~1 of the procedure of
Thm.~\ref{thm:decide} in Sect.~\ref{sec:stab}, for an affine
loop~\eqref{eq:slc-lin-loop} with rational coefficients, $n$ variables
and $m$ constraints. Step~1 performs at most $n$ blow-ups,
since each one removes a variable, so it suffices to look at a single
blow-up step. We restrict to affine loops, since there the candidate
eigenvalues are known in advance: by (Q2), every eigenvalue that appears
during the blow-ups is an eigenvalue of the input matrix $U$. For a general
\slc loop, finding an eigen-pair $(\vec u,\lambda\vec u)\in\dct$ with an
unknown $\lambda>0$ is a bilinear problem, not a linear program.

\paragraph{Rational eigenvalues.}
Suppose that all the real eigenvalues $\mu>1$ of $U$ are rational. They are
the rational roots of the characteristic polynomial of $U$, and they are
computed once, in polynomial time~\cite{LenstraLL82}.
A blow-up step consists of three parts.
\begin{itemize}
\item \emph{Finding an eigen-pair.} For each candidate $\mu$, compute a
  basis of $\ker(U-\mu I)$ by Gaussian elimination, and look for $\vec u$
  in $\ker(U-\mu I)\cap G$ with $u_j=1$ or $u_j=-1$, for each $j$, which
  are $2n$ linear programs. All of this is over
  $\rats$ and takes polynomial time~\cite{Schrijver86}. Moreover, the
  direction $\vec u$ can be taken to be a basic solution of one of these linear
  programs, so it is rational, with bit size polynomial in that of the
  loop. Note that a rational eigenvalue has a rational eigenvector in $G$
  whenever it has one at all, since $\ker(U-\mu I)\cap G$ is then a
  rational polyhedral cone.
\item \emph{The update.} By Lemmas~\ref{lem:blowup-affine}
  and~\ref{lem:line-quotient}(c), the new update is $\qt U=\pi U\sigma$ and
  $\pi(\vec c)$. Since $\vec u$ is rational, so
  are $\pi$ and $\sigma$, and these are matrix products of polynomial cost.
\item \emph{The guard.} The new guard
  $\qt{\poly P}=\{\qt{\vec x}\mid\exists s.~B(\sigma(\qt{\vec x})+s\vec
  u)\le\vec b\}$ is obtained by eliminating the single variable $s$, e.g.,
  by Fourier--Motzkin elimination. This turns $m$ constraints into at most
  $m^2/4+m$ constraints, and at most doubles their bit size. Redundant
  constraints can then be removed by linear programming.
\end{itemize}
So each blow-up step takes time polynomial in the size of the current
loop, and the new loop is again rational.

The only problem is that the sizes may grow from one step to the next. The
guard is the main source: after $k$ blow-ups it is a projection of the
original guard along $k$ directions, which may have exponentially many
facets in $n$. This can be avoided by not eliminating $s$: we keep the
guard in the lifted form above, with one auxiliary variable per blow-up.
This form is still linear, since $\vec u$ is a fixed vector, and every
later test of Step~1, and the test of Step~2, is a linear program, in
which auxiliary variables are harmless. Similarly, the vectors $\vec u$ chosen in
later steps depend on those chosen before, and a direct estimate of their
bit sizes grows by a factor polynomial in $n$ in each step. So Step~1 is
polynomial for a fixed number of variables, and whether it is polynomial in
general is open.

\paragraph{Irrational eigenvalues.}
In general, the computations take place in the real number field generated
by the real eigenvalues $\mu>1$ that are used. Each blow-up step is the
same as above, but over this field instead of $\rats$, and linear
programming over a fixed real number field can be done in time polynomial
in the size of the encoding~\cite{AdlerB94}.
The difficulty is the degree of the field. If several of the eigenvalues
are roots of the same irreducible factor of the characteristic polynomial,
the field is close to its splitting field, whose degree over $\rats$ can be
as large as $n!$. For example, for the loop
\[
\while~(x_1+x_2+x_3\ge1)~\wdo~\matenv{x_1'\\x_2'\\x_3'}=\matenv{2&1&1\\1&3&1\\1&1&4}\matenv{x_1\\x_2\\x_3},
\]
the three real eigenvalues are roots of an irreducible cubic, all three
are used in blow-ups, and the field has degree $6$. So Step~1 is again
polynomial for a fixed number of variables, but it may be exponential in
$n$.

\section{Deciding the Existence of \mlrfs for Affine Loops}
\label{sec:stab}

For affine loops, eigen-pairs are the only obstacle. For an
affine loop with a nonempty guard, by~\eqref{eq:Ak-affine},
$C_k=\{\vec v\mid N^j\vec v\in G\ \text{for all}\ 0\le j<k\}$ with
$G=\{\vec v\mid B\vec v\le\cvz\}$, and once two consecutive cones coincide,
Cor.~\ref{cor:stab} decides the existence of a \mlrf. We show that, without
eigen-pairs, these cones always stabilize. So, after blowing up all
eigen-pairs, which preserves which sets $\distransitions_d$ are
empty~(Thm.~\ref{thm:blowup}), we can decide the existence of a \mlrf.
The main ingredient is the following lemma, which uses Brouwer's
fixed-point theorem.

\blem
\label{lem:cone-eigen}
Let $\poly{K}\ne\{\cvz\}$ be a closed, convex and pointed cone in
$\reals^n$, and let $M\in\reals^{n\times n}$ satisfy $M\poly{K}\subseteq
\poly{K}$ and $M\vec x\ne\cvz$ for all $\vec x\in\poly{K}\setminus\{\cvz\}$.
Then $M$ has an eigenvector in $\poly{K}$ with a positive eigenvalue.
\elem

\bprf
Let $\poly{S}$ be the unit sphere, and let $H$ be the convex hull of
$\poly{K}\cap\poly{S}$. Then $H$ is nonempty and compact~\cite[Th.~17.2]{Rockafellar70}, and
contained in $\poly{K}$, since $\poly{K}$ is convex.
Moreover $\cvz\notin H$: if
$\cvz=\sum_it_i\vec x_i$ with $\vec x_i\in\poly{K}\cap\poly{S}$, $t_i\ge0$,
$\sum_it_i=1$ and $t_1>0$, then $-\vec x_1=\frac1{t_1}\sum_{i\ge2}t_i\vec
x_i\in\poly{K}$, i.e., $\poly{K}$ has a line,
contradicting pointedness.
Hence $M\vec x\ne\cvz$ on $H$, and $f(\vec
x)=M\vec x/\|M\vec x\|$ is a continuous map from $H$ to
$\poly{K}\cap\poly{S}\subseteq H$. By Brouwer's fixed-point theorem,
$f(\vec x)=\vec x$ for some $\vec x\in H$, i.e., $M\vec x=\|M\vec x\|\,\vec x$
with $\|M\vec x\|>0$.
\eprf

We also use the following standard fact. For $N\in\reals^{n\times n}$, the
images $\img N^j$ decrease, and once two consecutive ones coincide they stay
equal. Since each strict decrease lowers the dimension, they stabilize from
some $j\le n$ on. So $V_1=\img N^n$ satisfies $NV_1=V_1$, and $N$ is
injective on $V_1$.

\bthm
\label{thm:stab}
Let $G\subseteq\reals^n$ be a polyhedral cone, $N\in\reals^{n\times n}$,
and $C_k=\{\vec v\mid N^j\vec v\in G\ \text{for all}\ 0\le j<k\}$. If $N$ has no
eigenvector in $G$ with a positive eigenvalue, then $C_k=C_{k+1}$ for some
$k$.
\ethm

The proof has two parts. First, we transform $(G,N)$ into a pair
$(\qt{G},\qt{N})$ such that $C_k$ stabilizes iff $\qt{C}_k$ does
(Lem.~\ref{lem:stab-quotient}). The new pair still has no such eigenvector, and,
in addition, the only $\qt{N}$-invariant subspace contained in
$\lineality(\qt{G})$ is $\{\cvz\}$. Such subspaces can be removed, since
their orbits stay in $G$ forever even without eigenvectors, e.g., when $N$
rotates a plane contained in $G$, so they are contained in every $C_k$. Removing them
is necessary for the use of Lem.~\ref{lem:cone-eigen}.

Second, we show that $\qt{C}_k$ of a pair with these two properties, such as
$(\qt{G},\qt{N})$, does stabilize. A direction $\qt{\vec v}$ can belong to
$\qt{C}_k$ for large $k$ in two ways: either its orbit $\qt{\vec
v},\qt{N}\qt{\vec v},\qt{N}^2\qt{\vec v},\ldots$ reaches $\cvz$, i.e.,
$\qt{\vec v}$ is \emph{dying}, or it stays in $\qt{G}$ forever without
vanishing. Dying directions are harmless: their orbit is $\cvz$ from step
$n$ on, since the kernels $\ker\qt{N}^j$ stop growing after at most $n$
steps, so a dying direction in $\qt{C}_n$ is in $\qt{C}_j$ for all $j\ge
n$. Def.~\ref{def:tails} separates the first $n$ vectors of an orbit
from the rest, which lies in $V_1=\img\qt{N}^n$, where no nonzero orbit
vanishes. Lem.~\ref{lem:no-orbit} shows, using Lem.~\ref{lem:cone-eigen},
that no nonzero orbit in $V_1$ stays in $\qt{G}$ forever, and
Lem.~\ref{lem:uniform-h} shows, by compactness, that a uniform bound
$h$ on the number of steps before such orbits leave $\qt{G}$ exists, without
computing it, so $\qt{C}_k$ stabilizes from $k=n+h$ on.

\blem
\label{lem:stab-quotient}
Let $G$ and $N$ be as in Thm.~\ref{thm:stab}. Let $\Lambda$ be the largest
$N$-invariant subspace contained in $\lineality(G)$ (see
Sect.~\ref{sec:prelim:linalg}), let $\pi$ be the quotient map by
$\Lambda$, let $\qt{N}$ be the map induced by $N$ (see (Q2)), let
$\qt{G}=\pi(G)$, and let $\qt{C}_k=\{\qt{\vec v}\mid\qt{N}^j\qt{\vec
v}\in\qt{G}\ \text{for all}\ 0\le j<k\}$. Then $\qt{G}$ is a polyhedral
cone, and
\begin{enumerate}[(a)]
\item $C_k=\pi^{-1}(\qt{C}_k)$ for all $k$, and hence $C_k=C_{k+1}$ iff
  $\qt{C}_k=\qt{C}_{k+1}$;
\item $\qt{N}$ has no eigenvector in $\qt{G}$ with a positive eigenvalue;
\item the only $\qt{N}$-invariant subspace contained in
  $\lineality(\qt{G})$ is $\{\cvz\}$.
\end{enumerate}
\elem

\bprf
By (Q1) and (Q2), $\pi$ is linear and surjective with $\ker\pi=\Lambda$,
$\qt{N}$ exists since $N\Lambda\subseteq\Lambda$, and $\pi(N^j\vec
v)=\qt{N}^j\pi(\vec v)$. Moreover, $\qt{G}$ is polyhedral~(Sect.~\ref{sec:prelim:poly}).
\begin{enumerate}[(a)]
\item Since $\Lambda\subseteq\lineality(G)$, we have $G+\Lambda=G$, so
  $G=\pi^{-1}(\qt{G})$ by (Q1), i.e., $\vec x\in G$ iff $\pi(\vec x)\in\qt{G}$.
  Taking $\vec x=N^j\vec v$, and since $\pi(N^j\vec v)=\qt{N}^j\pi(\vec v)$,
  we get $N^j\vec v\in G$ iff $\qt{N}^j\pi(\vec v)\in\qt{G}$, for every $j$.
  Hence $\vec v\in C_k$ iff $\pi(\vec v)\in\qt{C}_k$, i.e.,
  $C_k=\pi^{-1}(\qt{C}_k)$. So $\qt{C}_k=\qt{C}_{k+1}$ implies
  $C_k=C_{k+1}$ by applying $\pi^{-1}$, and the converse by applying $\pi$,
  since $\pi(\pi^{-1}(A))=A$ for every $A$, as $\pi$ is surjective.
\item Suppose that $\qt{N}\qt{\vec u}=\lambda\qt{\vec u}$ with $\lambda>0$
  and $\cvz\ne\qt{\vec u}\in\qt{G}$, and pick $\vec u$ with $\pi(\vec
  u)=\qt{\vec u}$, which exists since $\pi$ is surjective. Then $\vec u\in G$ by (a), and $\vec u\notin\Lambda$.
  The space $E$ spanned by $\vec u$ and $\Lambda$ has dimension
  $\dim\Lambda+1$, and $N-\lambda I$ maps it into $\Lambda$. Indeed,
  $\pi((N-\lambda I)\vec u)=\qt{N}\qt{\vec u}-\lambda\qt{\vec u}=\cvz$, so
  $(N-\lambda I)\vec u\in\ker\pi=\Lambda$, and $(N-\lambda I)\vec
  l=N\vec l-\lambda\vec l\in\Lambda$ for every $\vec l\in\Lambda$, since
  $N\Lambda\subseteq\Lambda$. By rank--nullity, $N-\lambda I$ is not
  injective on $E$, i.e., $(N-\lambda I)\vec w=\cvz$, and hence $N\vec
  w=\lambda\vec w$, for some $\cvz\ne\vec w=s\vec u+\vec l$ with $\vec
  l\in\Lambda$. Since $\vec u\in G$ and
  $G+\Lambda=G$, we get $\vec w\in G$ if $s\ge0$, and $-\vec w\in G$ if
  $s\le0$. So $N$ has an eigenvector in $G$ with the eigenvalue
  $\lambda>0$, a contradiction.
\item Let $\qt{W}\subseteq\lineality(\qt{G})$ be $\qt{N}$-invariant, and
  let $W=\pi^{-1}(\qt{W})$, which is a subspace since $\pi$ is linear.
  Then $W$ is $N$-invariant: for $\vec v\in W$, we
  have $\pi(\vec v)\in\qt{W}$, so $\qt{N}\pi(\vec v)\in\qt{W}$, and thus
  $\pi(N\vec v)\in\qt{W}$ since $\pi(N\vec v)=\qt{N}\pi(\vec v)$, i.e.,
  $N\vec v\in W$. Moreover, $W\subseteq G$ by (a), so
  $W\subseteq\lineality(G)$. By the maximality of $\Lambda$,
  $W\subseteq\Lambda=\ker\pi$, so $\qt{W}=\pi(W)=\{\cvz\}$.
\end{enumerate}
\eprf

The following example shows why the subspace $\Lambda$ has to be removed.

\bexm
\label{ex:stab-quotient}
Let $n=3$, $G=\{\vec v\mid v_3\ge0\}$, and let $N$ rotate
the $(v_1,v_2)$-plane by $90^\circ$ and map $\vec e_3$ to $-\vec e_3$,
i.e., $N\vec v=(-v_2,v_1,-v_3)^\trans$. The only real eigenvalue of $N$ is
$-1$, so the hypothesis holds. The plane $\{v_3=0\}$ is $\lineality(G)$,
and it is $N$-invariant, so $\Lambda=\{v_3=0\}$. Every orbit in this plane
stays in $G$ forever, and the cone generated by such an orbit is the whole
plane, which is not pointed. So Lem.~\ref{lem:no-orbit} below would fail
without Lem.~\ref{lem:stab-quotient}.
Since $\Lambda$ is the $(v_1,v_2)$-plane, the quotient forgets $v_1$ and
$v_2$, i.e., $\pi(\vec v)=v_3$. Formally, take $\vec e_1,\vec e_2$ as a
basis of $\Lambda$ and complete it by $\vec e_3$ to a basis of $\reals^3$.
Then the coordinates of $\vec v$ in the basis $\vec e_3,\vec e_1,\vec e_2$
are $(v_3,v_1,v_2)$, and $\pi$ keeps the first one. Then $\pi(N\vec v)=-v_3=-\pi(\vec v)$, so
$\qt{N}=-1$, and $\qt{G}=\pi(G)=\{z\mid z\ge0\}$. Then
$\qt{C}_1=\qt{G}$ and $\qt{C}_k=\{z\mid z\ge0,\ -z\ge0\}=\{0\}$ for
$k\ge2$, so $C_k=\pi^{-1}(\qt{C}_k)=\{v_3=0\}$ for $k\ge2$.
\eexm

\bdfn
\label{def:tails}
Let $N\in\reals^{n\times n}$, $G\subseteq\reals^n$ a polyhedral cone, and
$V_1=\img N^n$. We cut the orbit of $\vec v\in\reals^n$ into its first $n$
vectors, the \emph{head},
and the rest, the \emph{tail}:

\smallskip
\noindent
\begin{minipage}{\textwidth}
\centering
\(
\underbrace{\vec v,\ N\vec v,\ \ldots,\ N^{n-1}\vec v}_{\text{head}},\
\underbrace{\vec y,\ N\vec y,\ N^2\vec y,\ \ldots}_{\text{tail}},
\qquad\text{where}\ \vec y=N^n\vec v.
\)
\end{minipage}

\smallskip
\noindent
For $l\ge0$, we let
$T_l=\{\vec y\in V_1\mid N^i\vec y\in G\ \text{for all}\ 0\le i<l\}$.
\edfn

All vectors of the tail are in $V_1$, since $N^n\vec v\in\img N^n$ and $NV_1=V_1$, and,
since $N$ is injective on $V_1$, the tail is either identically $\cvz$, i.e., $\vec v$ is
dying, or never reaches $\cvz$. For $k\ge n$, $\vec v\in C_k$ iff its head is in
$G$, i.e., $\vec v\in C_n$, and the first $k-n$ vectors of its tail are in
$G$, i.e., $N^n\vec v\in T_{k-n}$. Hence
\begin{equation}
\label{eq:head-tail}
C_k=\{\vec v\in C_n\mid N^n\vec v\in T_{k-n}\}\qquad(k\ge n).
\end{equation}

\blem
\label{lem:no-orbit}
Let $G$, $N$, $V_1$ and $T_l$ be as in Def.~\ref{def:tails}, and assume
that $N$ has no eigenvector in $G$ with a positive eigenvalue, and that the
only $N$-invariant subspace contained in $\lineality(G)$ is $\{\cvz\}$.
Then $\bigcap_{l\ge0}T_l=\{\cvz\}$.
\elem

\bprf
Suppose that $\cvz\ne\vec y\in\bigcap_{l\ge0}T_l$, i.e., $\vec y\in
T_l$ for all $l$, so $\vec y\in V_1$ and $N^i\vec y\in G$ for
all $i\ge0$. Let $\poly{K}$ be the closure of $\cone\{N^i\vec y\mid
i\ge0\}$. We check the hypotheses of Lem.~\ref{lem:cone-eigen} for
$\poly{K}$ and $M=N$. $\poly{K}$ is a closed convex cone containing $\vec
y\ne\cvz$. $\poly{K}\subseteq G\cap V_1$, since $G\cap V_1$ is a closed
convex cone containing the orbit. $N\poly{K}\subseteq\poly{K}$, since $N$
maps the orbit into itself and is linear and continuous. $\poly{K}$ is
pointed: $\lineality(\poly{K})$ is $N$-invariant, since
$N\poly{K}\subseteq\poly{K}$, and contained in $\lineality(G)$, since
$\poly{K}\subseteq G$, so it is $\{\cvz\}$ by the second assumption.
Finally, $N\vec x\ne\cvz$ for $\vec x\in\poly{K}\setminus\{\cvz\}$, since
$\poly{K}\subseteq V_1$ and $N$ is injective on $V_1$. So by Lem.~\ref{lem:cone-eigen} $N$ has an
eigenvector in $\poly{K}\subseteq G$ with a positive eigenvalue,
contradicting the first assumption.
\eprf

\blem
\label{lem:uniform-h}
Let $T_l$ be as in Def.~\ref{def:tails}. If $\bigcap_{l\ge0}T_l=\{\cvz\}$,
then $T_h=\{\cvz\}$ for some $h$.
\elem

\bprf
Let $\poly{S}$ be the unit sphere and $A_l=T_l\cap\poly{S}$. Since $T_l$
is a cone, $T_l=\{\cvz\}$ iff $A_l=\emptyset$, and
$\bigcap_lA_l=\bigcap_l(T_l\cap\poly{S})=(\bigcap_lT_l)\cap\poly{S}=\emptyset$. Each $T_l$ is closed,
since $G$ is closed and $N^i$ is continuous, so the $A_l$ are compact, and
they decrease. By Cantor's intersection theorem, some $A_h$ is empty.
\eprf

The value of $h$, and hence the number of steps before stabilization, is not
bounded in terms of $n$, see Ex.~\ref{ex:2B} below.

\bprf[of Thm.~\ref{thm:stab}]
By Lem.~\ref{lem:stab-quotient}, we may replace $(G,N)$ by
$(\qt{G},\qt{N})$, of dimension at most $n$, which satisfies the assumptions of
Lem.~\ref{lem:no-orbit}, without affecting stabilization. By
Lemmas~\ref{lem:no-orbit} and~\ref{lem:uniform-h}, $T_h=\{\cvz\}$ for some
$h$, hence $T_l=\{\cvz\}$ for all $l\ge h$, and, by~\eqref{eq:head-tail},
$C_k=\{\vec v\in C_n\mid N^n\vec v=\cvz\}=C_n\cap\ker N^n$ for all $k\ge
n+h$. In words, after $n+h$ steps only the dying directions of $C_n$ remain.
\eprf

Recall from Sect.~\ref{sec:blowup} that blow-ups need $\lambda>0$, and
that we claimed that the case $\lambda=0$ is harmless for affine
loops. Indeed, a pair $(\vec u,\cvz)\in\dct$ with $\vec u\ne\cvz$ corresponds to
an eigenvector $\vec u\in G\cap\ker N$ with $\lambda=0$, which is dying, and Thm.~\ref{thm:stab} does not exclude such
eigenvectors, so they do not prevent stabilization.

In terms of loops, Thm.~\ref{thm:stab} reads as follows.

\bcor
\label{cor:stab-affine}
Let $\transitions$ be an affine loop, possibly with real coefficients, with
a nonempty guard whose $\dct$ has no eigen-pair. Then its chain-start cones
stabilize.
\ecor

\bprf
By~\eqref{eq:Ak-affine}, the cones $C_k$ are those of Thm.~\ref{thm:stab}
for $G=\{\vec v\mid B\vec v\le\cvz\}$ and $N=U-I$, and an eigenvector $\vec
u\in G$ of $N$ with an eigenvalue $\lambda>0$ gives the eigen-pair $(\vec
u,\lambda\vec u)\in\dct$.
\eprf

\bthm
\label{thm:decide}
\mlrfq is decidable for affine \slc loops. Moreover, when a \mlrf exists, its
minimal depth can be computed.
\ethm

\bprf
The input is an affine loop~\eqref{eq:slc-lin-loop} over $n$ variables.
If its guard is empty, i.e., $\{\vec x\mid B\vec x\le\vec b\}=\emptyset$,
the answer is \emph{yes} (depth $0$), so assume it is nonempty.
\begin{enumerate}
\item[\textbf{1.}] \emph{Blow-ups.} While the current loop has a real
  eigenvalue $\mu>1$ of $U$ with $\ker(U-\mu I)\cap G\ne\{\cvz\}$, where
  $G=\{\vec v\mid B\vec v\le\cvz\}$, replace it by its blow-up along
   a nonzero $\vec u\in\ker(U-\mu I)\cap G$ (Lem.~\ref{lem:blowup-affine}),
  and set $n:=n-1$. Such a $\vec u$ can be found by linear programming,
  since $\ker(U-\mu I)\cap G$ is polyhedral.
\item[\textbf{2.}] \emph{Existence.} For the loop obtained in Step~1, let $N=U-I$,
  and compute $C_n$ by~\eqref{eq:Ak-affine}, $\Lambda=\{\vec v\mid N^j\vec
  v\in\lineality(G)\ \text{for all}\ 0\le j<n\}$ and $C_\infty=\{\vec v\in
  C_n\mid N^n\vec v\in\Lambda\}$. If
  $\distransitions\cap(\reals^n\times C_\infty)\ne\emptyset$, answer
  \emph{no}.
\item[\textbf{3.}] \emph{Depth.} Otherwise, answer \emph{yes}, and, if the minimal depth
  is needed, compute $\distransitions_0,\distransitions_1,\ldots$ of the \emph{input} loop
  by~\eqref{eq:Rk-cones} and~\eqref{eq:Ak-affine}, i.e.,
  $\distransitions_{d+1}$ adds the inequalities $BN^d(N\vec x+\vec
  c)\le\cvz$ to those of $\distransitions_d$, until
  $\distransitions_d=\emptyset$. The minimal depth is $d$.
\end{enumerate}
Step~1 ends after at most $n$ blow-ups, and by Lem.~\ref{lem:blowup-affine}
and Thm.~\ref{thm:blowup} the loop remains affine, with a nonempty guard,
and with sets $\distransitions_d$ that are empty for exactly the same $d$ as
those of the input loop. The final loop has no eigen-pair. So, by the proof
of Thm.~\ref{thm:stab}, the cones of Lem.~\ref{lem:stab-quotient} satisfy
$\qt{C}_k=\{\qt{\vec v}\in\qt{C}_n\mid\qt{N}^n\qt{\vec v}=\cvz\}$ for all
$k\ge n+h$. By Lem.~\ref{lem:stab-quotient}(a), and since
$\pi(N^n\vec v)=\qt{N}^n\pi(\vec v)$ and $\ker\pi=\Lambda$, we get
$C_k=C_\infty$ for all $k\ge n+h$, where $\Lambda$, the largest
$N$-invariant subspace contained in $\lineality(G)$, is as in Step~2.
Since the $C_k$ decrease, $C_\infty\subseteq C_k$ for all $k$. So,
by~\eqref{eq:Rk-cones}, some $\distransitions_k$ of the final loop is empty
iff $\distransitions\cap(\reals^n\times C_\infty)=\emptyset$, and, by
Thm.~\ref{thm:blowup}, the same holds for the input loop. Hence the answer
is correct by Thm.~\ref{thm:F-mlrf}, which we apply only to the input loop,
and Step~3 terminates with the minimal $d$. If $n$ reached $0$, Step~2 answers
\emph{no}, as expected~(Sect.~\ref{sec:blowup}). All steps are effective,
since by (Q2) the eigenvalues used in Step~1 are eigenvalues of $U$, so
Steps~1 and~2 are exact in the real algebraic field they generate, and
Step~3 is over $\rats$.
\eprf

\begin{remark}
\label{rem:early-yes}
Step~3 alone, i.e., computing $\distransitions_0,\distransitions_1,\ldots$
of the input loop until one is empty, finds the minimal depth whenever a
\mlrf exists, without any blow-up. Steps~1 and~2 are needed to answer
\emph{no}, and hence to know that Step~3 terminates. Note that the cones
$C_k$ of the input loop need not stabilize even when a \mlrf exists. For
example, for
\[
\while~(x_1\ge x_2,\ x_2\ge1,\ x_3\ge0)~\wdo~x_1'=2x_1,\ x_2'=3x_2,\
x_3'=x_3+x_4,\ x_4'=x_4-1,
\]
we have $\distransitions_2=\emptyset$, since $C_2$ requires $v_4\ge0$,
while every displacement has $x_4'-x_4=-1$. However, the cones keep
shrinking because of $x_1$ and $x_2$: for $k\ge2$,
\[
C_k=\{\vec v\mid v_1\ge2^{k-1}v_2,\ v_2\ge0,\ v_3\ge0,\ v_4\ge0\},
\]
as in Ex.~\ref{ex:race-disp}. So the stabilization of the cones of the
input loop cannot replace Steps~1 and~2.
\end{remark}

When the guard is nonempty and bounded, its recession cone is $\{\cvz\}$,
i.e., $G=\{\cvz\}$. Then Step~1 does nothing, $C_n=C_\infty=\{\cvz\}$, and
Step~2 answers \emph{no} iff $N\vec x+\vec c=\cvz$, i.e., $U\vec x+\vec
c=\vec x$, for some $\vec x$ in the guard. Otherwise, Step~3 finds
$\distransitions_1=\emptyset$, since $C_1=G=\{\cvz\}$. So the procedure
answers \emph{yes}, with an \lrf, iff the guard contains no fixed point of
the update. This agrees with~\cite{Ben-AmramDG19}, where it is shown that
a loop with a bounded guard terminates iff it has an \lrf.

We illustrate the procedure on some examples.

\bexm
\label{ex:stab-xyz}
For the loop of Ex.~\ref{ex:F-xyz}, $U$ has the single eigenvalue $1$, so
no blow-up is needed, and $N$ is nilpotent, with $N^3=0$. With $B=(-1\ 0\
-1)$,
\[
BN^0\vec v=-v_1-v_3,\quad BN\vec v=-v_2,\quad BN^2\vec v=-v_3,\quad
BN^3=0,
\]
so $C_3=\{\vec v\mid v_1+v_3\ge0,\ v_2\ge0,\ v_3\ge0\}$, and
$C_\infty=C_3$, since $N^3=0$. The displacement $N\vec x+\vec
c=(x_2,x_3,-1)^\trans$ is never in $C_\infty$, since its last component is
negative, so Step~2 answers \emph{yes}. Step~3 then finds
$\distransitions_3=\emptyset$ and $\distransitions_2\ne\emptyset$, as in
Ex.~\ref{ex:F-xyz}, so the minimal depth is $3$.
\eexm

\bexm
\label{ex:omega}
Consider the loop

\medskip
\noindent
\begin{minipage}{\textwidth}
\centering
\(
\while~(x\ge0,\ y\ge0,\ x\ge y,\ z+y\ge0)~\wdo~x'=2x,\ y'=3y,\ z'=z-1+y
\)
\end{minipage}

\medskip
\noindent
which is terminating: if $y>0$ then $y$ eventually exceeds $x$, and if $y=0$ then $z$
decreases. Step~1 first blows up along $\vec e_1$, an eigenvector of $U$
with eigenvalue $2$ in $G$. The remaining loop on $(y,z)$, with guard
$y\ge0,\ z+y\ge0$ and update $y'=3y$, $z'=z-1+y$, has the eigenvector
$(2,1)^\trans$ with eigenvalue $3$ in its $G$. Blowing it up gives the
variable $s=z-\frac12y$, with update $s'=s-1$ and guard \emph{true}. Its
$N=0$, $C_1=C_2=\reals$, and every displacement lies in $C_1$, so there is no
\mlrf, although the loop terminates. Note that $(0,2,1)^\trans$ is an
eigenvector of the original $U$, but it is not in the original $G$, since it
violates $u_x\ge u_y$. This is why Step~1 looks for eigen-pairs again after
each blow-up.
\eexm

\bexm
\label{ex:2B}
For an integer $\beta\ge1$, consider the loop~\cite{Ben-AmramG17}

\medskip
\noindent
\begin{minipage}{\textwidth}
\centering
\(
\while~(x\ge1,\ y\ge1,\ x\ge y,\ 2^{\beta}y\ge x)~\wdo~x'=2x,\ y'=3y.
\)
\end{minipage}

\medskip
\noindent
Here $N=\mathrm{diag}(1,2)$, whose eigenvectors are, up to scaling,
$\vec e_1$ and $\vec e_2$, with the positive eigenvalues $1$ and $2$.
However, neither is in $G=\{u_1\ge u_2\ge0,\ 2^{\beta}u_2\ge u_1\}$, since
$\vec e_1$ violates $2^{\beta}u_2\ge u_1$ and $\vec e_2$ violates $u_1\ge
u_2$. So there is no eigen-pair, no blow-up is needed,
and $C_k=\{2^{\beta}u_2\ge u_1\ge2^{k-1}u_2\ge0\}$ for $k\ge1$. By~\eqref{eq:Rk-cones},
$\distransitions_d\ne\emptyset$ iff some transition satisfies $2^dy\le
x\le2^{\beta}y$, i.e., iff $d\le\beta$, so the minimal depth is $\beta+1$,
in accordance with~\cite{Ben-AmramG17}. In particular, the number of
iterations of Step~3 is not bounded by any function of the number of
variables.
\eexm

\paragraph{Integer loops.}
For an affine loop, \mlrfz is \mlrfq for its integer hull
$\inthull{\transitions}$ (Sect.~\ref{sec:prelim:mlrf}), which is the
affine loop
$\while~(\vec x\in\proj{\vec x}{\inthull{\transitions}})~\wdo~\vec
x'=U\vec x+\vec c$, and when $U$ and $\vec c$ are integral,
$\proj{\vec x}{\inthull{\transitions}}$ can be replaced by the integer
hull of the guard~\cite{Ben-AmramG13jv}. Hence Thm.~\ref{thm:decide}
also covers \mlrfz, and real loops by Rem.~\ref{rem:real-loops}.

\bexm
\label{ex:ints}
Consider the loop~\cite{Ben-AmramG17}
\[
\while~(x_2-x_1\le0,\ x_1+x_2\ge1,\ x_3\ge0)~\wdo~x_1'=x_1,\
x_2'=x_2-2x_1+1,\ x_3'=x_3+10x_2+9.
\]
Over $\rats$ it does not terminate (start at $(\frac12,\frac12,0)$), and
the procedure answers \emph{no}. Over $\ints$, the integer hull adds the
constraint $x_1\ge1$, and the procedure answers \emph{yes}, with minimal
depth $1$: indeed $x_1+x_2$ is an \lrf for the integer hull, since
$x_1+x_2\ge1$ and it decreases by $2x_1-1\ge1$. In~\cite{Ben-AmramG17}, the \mlrfs
$\tuple{10x_2,x_3}$ for the integer points and $\tuple{10x_2+10,x_3}$ for
the integer hull are given, both of depth $2$. So, by the above, they are
not of minimal depth.
\eexm

\subsection{Complexity and the Depth}
\label{sec:depth-bound}

The cost of Step~1 of the procedure of Thm.~\ref{thm:decide} is
discussed in Sect.~\ref{sec:blowup-complexity}. After the blow-ups,
existence needs only the single linear program of Step~2. The minimal depth is a different matter. Step~3 works on the input
loop, so it is over $\rats$, and its $d$-th iteration consists of linear
programs whose size is polynomial in $d$ and in the size of the loop.
However, the number of iterations of Step~3, i.e., the minimal depth, is
not bounded by a polynomial in the size of the loop, even for loops
with two variables and no eigen-pair, as we show next.

For an affine loop that has a \mlrf, the proof of Thm.~\ref{thm:stab}
shows that the minimal depth is at most the number of steps before the
cones of the final loop of the procedure stabilize, i.e., $n+h$, where $h$
is the bound of Lem.~\ref{lem:uniform-h}. However, the argument is not
constructive, since Lemmas~\ref{lem:no-orbit} and~\ref{lem:uniform-h} rely
on Brouwer's fixed-point theorem and on compactness, so
it gives no explicit bound on $h$. Example~\ref{ex:2B} shows that the
depth is not bounded by a function of $n$ alone. The following example
shows that it can be exponential in the bit size of the loop. For an
integer $m\ge1$, consider
\[
\while~(x_2\ge1)~\wdo~x_1'=(m+1)x_1-x_2,\ x_2'=x_1+(m+1)x_2.
\]
Here $N=\left(\begin{smallmatrix}m&-1\\1&m\end{smallmatrix}\right)$ has
the eigenvalues $m\pm i$, so there is no eigen-pair. Write $N=rR_\theta$,
where $r=\sqrt{m^2+1}$ and
\[
R_\theta=\begin{pmatrix}\cos\theta&-\sin\theta\\\sin\theta&\cos\theta\end{pmatrix}
\]
is the counterclockwise rotation by
$\theta=\arctan\frac1m\in(0,\frac\pi2]$, so that $\cos\theta=\frac mr$ and
$\sin\theta=\frac1r$. Since $R_\theta^j=R_{j\theta}$, we get
\[
N^j=r^jR_{j\theta}=r^j\begin{pmatrix}\cos j\theta&-\sin j\theta\\\sin j\theta&\cos j\theta\end{pmatrix},
\]
i.e., $N^j$ scales by $r^j$ and rotates by $j\theta$. Here $G=\{\vec v\mid v_2\ge0\}$
is the upper half-plane, so, by~\eqref{eq:Rk-cones} and~\eqref{eq:Ak-affine},
$\distransitions_k\ne\emptyset$ iff some $\vec x$ with $x_2\ge1$
satisfies $N^j\vec x\in G$ for all $1\le j\le k$. Let
$\varphi\in(0,\pi)$ be the angle of $\vec x$. The angle of $N^j\vec x$ is
$\varphi+j\theta$, and since $\theta<\pi$ these angles cannot jump over
the lower half-plane. So $N^j\vec x\in G$ for all $1\le j\le k$ iff
$\varphi+k\theta\le\pi$, and such a $\varphi>0$ exists iff $k\theta<\pi$.
Hence the minimal depth of a \mlrf is the least $k$ with $k\theta\ge\pi$,
i.e., $\lceil\pi/\arctan\frac1m\rceil$ (here $\pi$ is the number
$3.14\ldots$). Since $\arctan\frac1m<\frac1m$, this is more than $\pi m$,
while $m$ has only $\log m$ bits. For example, it is $4,7,13,26,51,101$
for $m=1,2,4,8,16,32$.

We expect a matching upper bound of the form $2^{\mathrm{poly}(n,L)}$,
where $L$ is the bit size of the loop, by making Lemmas~\ref{lem:no-orbit} and~\ref{lem:uniform-h}
quantitative. This would require lower bounds on the gaps between the
moduli of distinct eigenvalues of $N$, on the arguments of its non-real
eigenvalues, and on the distance from $G$ of its positive eigenvectors,
in the spirit of the work on the termination of linear
loops~\cite{Tiwari:04,Braverman06,Ouaknine2015siglog}. Note that the
blown-up loops may have irrational coefficients. However, by (Q2), all
the eigenvalues involved are eigenvalues of the input matrix $U$, so the
bounds can be stated in terms of the original rational loop.
Zhao et al.~\cite{ZhaoZG26} claim such an upper bound, $2^{\mathrm{poly}(L)}$,
and that it is tight for every fixed $n\ge2$.

So, for our procedure, the complexity of \mlrfq for affine loops depends
on the cost of Step~1, which is open. Zhao et al.~\cite{ZhaoZG26} claim
that the problem is in \ptime for affine loops, by different means.

\subsection{Implementation and Experiments}
\label{sec:experiments}

The procedure of Thm.~\ref{thm:decide} has been implemented in Python on top of
SageMath~\cite{sagemath}, with exact arithmetic over $\rats$, or over
the real number field generated by the eigenvalues used in Step~1. Its
purpose is to show that the procedure is practical, not to be
particularly efficient. It is publicly available at \url{https://github.com/genaim/mlrf}. We
tested it on the examples of this paper and of the
literature~\cite{Braverman06,LeikeHeizmann15,Ben-AmramG17,Ben-AmramDG19}, and on $1300$ randomly
generated loops with up to $6$ variables, more than a quarter of which
require blow-ups, some of them along irrational eigenvectors.
Each loop takes $0.01$\,s on average, and
at most $0.64$\,s.

We generated random affine loops with $n$ variables and $m$ guard
constraints, where the entries of $B$ and $\vec b$ are integers in
$[-3,3]$, and those of $\vec c$ in $[-2,2]$. The matrix $U$ is either drawn with integer entries in $[-3,3]$,
or, with probability $0.55$, as $VDV^{-1}$ for a random invertible integer
matrix $V$ and a diagonal matrix $D$ with entries in
$\{-1,0,1,2,3,\frac12\}$, which makes eigen-pairs frequent. For every
loop, we compared the answer of the procedure with the linear program
of~\cite{Ben-AmramG17} for \mlrfs of a given depth: for a \emph{yes} with
minimal depth $d$, there must be a \mlrf of depth $d$ and none of depth
$d-1$, and for a \emph{no}, there must be none of depth up to
$6$. There were no mismatches.
Table~\ref{tab:experiments} summarizes the results. The times are those of
the procedure alone, without the cross-check, on a laptop with an Intel
Core Ultra~7 155U processor, as the median of five runs.

\begin{table}[h]
\centering
\caption{Results on random loops. The columns give the number of loops,
  of \emph{yes} and \emph{no} answers, the maximal minimal depth, the
  number of loops that require blow-ups (of which along irrational
  eigenvectors), and the total, average and maximal time in seconds.}
\label{tab:experiments}
\setlength{\tabcolsep}{4pt}
\begin{tabular}{cc|rrrr|rr|rrr}
\hline
$n$ & $m$ & loops & yes & no & depth & blow-ups & irr. & total & avg. & max\\
\hline
$1$--$3$ & $1$--$3$ & $1000$ & $530$ & $470$ & $8$ & $269$ & $63$ & $5.37$ & $0.005$ & $0.13$\\
$4$ & $2$--$4$ & $200$ & $125$ & $75$ & $11$ & $67$ & $21$ & $3.27$ & $0.016$ & $0.19$\\
$5$--$6$ & $3$--$6$ & $100$ & $73$ & $27$ & $7$ & $25$ & $1$ & $2.53$ & $0.025$ & $0.64$\\
\hline
\multicolumn{2}{c|}{total} & $1300$ & $728$ & $572$ & $11$ & $361$ & $85$ & $11.17$ & $0.009$ & $0.64$\\
\hline
\end{tabular}
\end{table}

\section{General \slc Loops}
\label{sec:general}

In this section we discuss to what extent the results of
Sect.~\ref{sec:stab} may extend to general \slc loops, where the update is
specified by arbitrary linear constraints. Sects.~\ref{sec:F}
and~\ref{sec:blowup}, except for Sect.~\ref{sec:blowup:affine}, apply to
general \slc loops: the existence of a \mlrf is characterized by the
chain-start cones $C_k$ (Cor.~\ref{cor:Rk-chain} and~\eqref{eq:Rk-cones}),
Cor.~\ref{cor:stab} still applies, and eigen-pairs can be blown up without
changing which sets $\distransitions_d$ are empty (Thm.~\ref{thm:blowup}).
What is missing is an analogue of Thm.~\ref{thm:stab}.

\paragraph{Two new phenomena.}
For a general \slc loop, $\dct$ is no longer the graph of a linear map,
and two new phenomena appear. First, a direction may have many successors,
so chains are no longer determined by their first element. Second, $\dct$
may contain \emph{degenerate directions}, i.e., pairs $(\cvz,\vec
v)\in\dct$ with $\vec v\ne\cvz$. They correspond to unbounded
nondeterministic jumps, since $(\vec x,\vec y)\in\distransitions$ implies
$(\vec x,\vec y+t\vec v)\in\distransitions$ for all $t\ge0$. For affine
loops neither phenomenon occurs. We conjecture that the second one is the
only additional obstacle.

\begin{conjecture}
\label{conj:stab}
If $\dct$ has no eigen-pair and no degenerate direction,
then the chain-start cones $C_k$ stabilize.
\end{conjecture}

\paragraph{Consequences of the conjecture.}
Together with Thm.~\ref{thm:blowup}, Conjecture~\ref{conj:stab} would
give a decision procedure for \mlrfq, as in Thm.~\ref{thm:decide}, for
the \slc loops without degenerate directions whose blow-ups also have no
degenerate directions. This additional condition is needed, since blowing
up can create degenerate directions. A pair $(s\vec u,\vec v)\in\dct$ with
$\vec v\notin\lineof{\vec u}$ becomes the degenerate direction
$(\cvz,\pi(\vec v))$ of $\qt{\dct}$, since $\pi(s\vec u)=\cvz$ and
$\pi(\vec v)\ne\cvz$.
The existence of an eigen-pair, needed to decide when to blow up, is
decidable also for general \slc loops. If $\dct=\{(\vec u,\vec w)\mid
H_1\vec u+H_2\vec w\le\cvz\}$, it asks whether $(H_1+\lambda H_2)\vec
u\le\cvz$ has a solution with $\vec u\ne\cvz$ for some $\lambda>0$. This
is a sentence of the first-order theory of the reals, which is decidable.

\paragraph{The case $\lambda=0$.}
Def.~\ref{def:eigen} excludes the pairs $(\vec u,\cvz)\in\dct$ with
$\vec u\ne\cvz$, since blowing them up may destroy the existence of a
\mlrf (see the discussion after Thm.~\ref{thm:blowup}), and
Conjecture~\ref{conj:stab} does not exclude them either. So the
conjecture asserts, in particular, that they are harmless, as they are for
affine loops. For general \slc loops, however, this is not clear. Such a
pair starts the chain $\vec u,\cvz,\cvz,\ldots$, i.e., $\vec u$ can
\emph{die} in one step, and more generally a direction may start a chain
that reaches $\cvz$ after some number of steps. Let $Z_j$ be the set of
directions that start a chain reaching $\cvz$ within $j$ steps. Since
$(\cvz,\cvz)\in\dct$, such a chain can be continued by zeros, so
$Z_j\subseteq C_k$ for all $k$. For affine loops, the chains are forced,
so $Z_j=C_j\cap\ker N^j$, and $Z_j=Z_n$ for $j\ge n$, since the kernels
$\ker N^j$ stop growing after at most $n$ steps. This is what makes dying
directions harmless in the proof of Thm.~\ref{thm:stab}. For general
\slc loops, the sets $Z_1\subseteq Z_2\subseteq\cdots$ are polyhedral
cones, but we do not know whether they stop growing, i.e., whether the
number of steps needed to die is bounded.

\paragraph{What is missing.}
Lem.~\ref{lem:no-orbit} has a relational analogue.
Suppose that $\dct$ has no degenerate direction, and that $\vec
y_0,\vec y_1,\ldots$ is an infinite chain of nonzero vectors such that the
closure $\poly{K}$ of the cone they generate is pointed. In the affine
case, this is what Lem.~\ref{lem:stab-quotient} ensures, by removing the
invariant subspaces of $\lineality(G)$, and for general \slc loops a
relational substitute for Lem.~\ref{lem:stab-quotient} would be needed as
well. Every $\vec v\in\poly{K}$ has a successor in $\poly{K}$, i.e., some
$\vec w\in\poly{K}$ with $(\vec v,\vec w)\in\dct$, and the absence of
degenerate directions bounds the size of the successors in terms of $\vec
v$. Applying Kakutani's fixed-point theorem to the normalized successor
relation on a compact base of $\poly{K}$ then gives a pair $(\vec
v,\rho\vec v)\in\dct$ with $\cvz\ne\vec v\in\poly{K}$ and $\rho\ge0$. For
$\rho>0$ it is an eigen-pair. However, the argument cannot exclude
$\rho=0$, which is precisely the case of a dying chain, i.e., of a chain
that reaches $\cvz$. In the affine case, dying directions are separated
beforehand, by passing to $\img N^n$ (Def.~\ref{def:tails}), and this has
no evident counterpart for general \slc loops. This suggests the following
problem, whose solution, together with the argument above, would be a
natural route to Conjecture~\ref{conj:stab}.

\begin{openproblem}
\label{open:rel-dying}
Let $\dct$ be a polyhedral cone with no degenerate direction and no
eigen-pair. Find relational substitutes for Lem.~\ref{lem:stab-quotient}
and Def.~\ref{def:tails}. That is:
\begin{enumerate}[(a)]
\item Reduce to the case where the chains generate pointed cones, as
  Lem.~\ref{lem:stab-quotient} does.
\item Separate the directions that start arbitrarily long chains only by
  dying, i.e., by reaching $\cvz$, from the other directions, as the
  heads and tails of Def.~\ref{def:tails} do.
\item Bound uniformly how long the other directions can keep starting
  chains.
\end{enumerate}
In particular, do the cones $Z_j$ stop growing?
\end{openproblem}

\paragraph{Concurrent work.}
Zhao et al.~\cite{ZhaoZG26} claim that the existence of a \mlrf is
decidable for general \slc loops (see Sect.~\ref{sec:related}). The
second proof in their appendix follows a route similar to the one
discussed in this section. It blows up eigen-pairs, takes quotients by
subspaces on which the lineality space of $\dct$ contains the graph of a
linear map, which corresponds to Open Problem~\ref{open:rel-dying}(a),
handles dying chains by considering only the middle parts of long
chains, and then applies Kakutani's fixed-point theorem, as in the
argument above. We have not checked their argument in detail.

\section{Related Work}
\label{sec:related}

Leike and Heizmann~\cite{LeikeHeizmann15}
introduced multiphase ranking templates, and, like~\cite{li2016depth},
synthesized \mlrfs of a given depth for general loops by non-linear
constraint solving. Bagnara and Mesnard~\cite{BagnaraM13PPDP} studied
``eventual linear ranking functions'', which are \mlrfs of depth~$2$, and
the method of~\cite{BorrallerasBLOR17} infers \mlrfs for general loops
incrementally, by solving safety problems using Max-SMT.
Ben-Amram and Genaim~\cite{Ben-AmramG17} settled the complexity of the
problem for \slc loops, proved the equivalence with nested and
lexicographic ranking functions, and showed that \mlrfs imply a linear
bound on the number of iterations. They also posed the decidability of
\mlrfs without a depth bound as an open problem.

Lexicographic-linear ranking functions (\llrfs) come in several
variants, which differ in where their components must be
nonnegative~\cite{Ben-AmramGOW:survey}. In the \llrfs of Alias et
al.~\cite{ADFG:2010}, all components are nonnegative on all
transitions. In those of Bradley et al.~\cite{DBLP:conf/cav/BradleyMS05},
each path of a multipath loop is ranked by a single component, which is
nonnegative on it. In those of Ben-Amram and
Genaim~\cite{Ben-AmramG13jv}, the ranking component and all the
preceding ones are nonnegative. For all three, an \llrf can be found in
polynomial time over the rationals, if one exists, but finding one of
minimal depth is $\mathsf{NP}$-complete for the variant of Bradley et
al.~\cite{BG:15:CAV}. The most general variant requires only the
ranking component to be nonnegative. For \slc loops it has the same
power as \mlrfs~\cite{Ben-AmramG17}, so the decidability of its
existence is the problem studied here. \llrfs are also synthesized
using Max-SMT~\cite{LarrazORR13} and extremal
counterexamples~\cite{DBLP:conf/pldi/GonnordMR15}.

Ben-Amram et al.~\cite{Ben-AmramDG19} introduced the operator
$\bkwopsym$ and the displacement representation, which we build on, and related \mlrfs to recurrent sets.
Yuan et al.~\cite{YuanLS21} precompute a bound on the depth for rational
\slc loops that satisfy certain conditions. For an affine loop, these
conditions amount to $BN^l=\lambda BN^r$ for some $r<l$ and
$\lambda\ge0$. This condition makes the constraints
$BN^j\vec v\le\cvz$ with $j\ge l$ of $C_k$ redundant, so it is
a special case of the stabilization of the $C_k$.

Concurrently with and independently of this work, Zhao et
al.~\cite{ZhaoZG26} claim that the existence of a \mlrf is
$\mathsf{coNP}$-complete for general \slc loops, over the rationals,
the reals and the integers, and decidable in polynomial time for affine
loops over the rationals and the reals.
Their main proof uses polynomial certificates, and an appendix gives a
second proof, based on quotients and a fixed-point argument, which is
related to ours.

The termination of affine loops is decidable over the
reals~\cite{Tiwari:04}, the rationals~\cite{Braverman06}, and the
integers~\cite{HOW19}, and, very recently, termination was shown
decidable also for general \slc loops over the reals~\cite{KarimovOW26}.
This is a different question, since a
terminating affine loop need not have a \mlrf (Ex.~\ref{ex:bra06}).
Deciding the existence of a \mlrf is nevertheless useful, since a \mlrf
is a termination witness that is easy to check, and it implies a linear
bound on the number of iterations~\cite{Ben-AmramG17}.
Still, the proof of~\cite{KarimovOW26} uses arguments similar to ours:
pairs $(\vec v,r\vec v)$ with $r\ge0$ in the recession cone of the loop,
which correspond to our eigen-pairs, quotient loops of lower dimension whose runs
are lifted to the original loop, and Kakutani's fixed-point theorem on
the cone of directions that start infinite chains. They are used for a
different purpose, though. There, they serve to construct an infinite run,
by induction on the dimension, when the loop does not terminate. Here,
the blow-ups remove the eigen-pairs without changing which sets
$\distransitions_d$ are empty, and the fixed-point argument shows that
the cones $C_k$ then stabilize.

\section{Conclusions}
\label{sec:conclusions}

We have shown that the existence of a \mlrf is decidable for affine
\slc loops, over the rationals, the reals and the integers, and that
the minimal depth can be computed. The procedure rests on three
ingredients: the description of the operator $\bkwopsym$ and the
displacement representation of~\cite{Ben-AmramDG19} by a decreasing
sequence of cones, the blow-up, which removes the eigen-pairs without
changing which sets $\distransitions_d$ are empty, and a fixed-point
argument showing that, without eigen-pairs, the cones of an affine
loop stabilize.
Several questions remain open for our approach. The first is the
complexity of the blow-ups. After the blow-ups, existence needs a single
linear program (Step~2 of Thm.~\ref{thm:decide}), so the complexity
depends on whether repeated blow-ups take polynomial time. Zhao et
al.~\cite{ZhaoZG26} claim that the problem is in \ptime for affine
loops, by different means. The second is the extension of our approach
to general \slc loops, where degenerate directions and chains of
unbounded length that reach $\cvz$ are the obstacles discussed in
Sect.~\ref{sec:general}. Zhao et al.\ claim decidability in this case
as well, and the second proof in their appendix suggests how our
approach might be extended. Finally, the sets $\distransitions_k$ may all
be nonempty while their intersection is empty, as in
Ex.~\ref{ex:race}. This suggests studying \mlrfs with infinitely many
components, which might prove termination of such loops.
 
\newcommand{\useofai}{This work started from extensive unpublished material of the author
and Amir M. Ben-Amram on this problem and on related ones. Among many
other things, it included
(1)~the identification of the operator $\bkwopsym$ and the displacement
representation as essential for solving the problem,
(2)~the identification of the directions along which a loop can expand
indefinitely, the eigen-pairs of this paper, as the obstacle to
the stabilization of $\distransitions_k$, and the observation that they do
not contribute to ranking,
(3)~proofs, for some special cases, that a ranking function can be
found when there are no such directions, and
(4)~attempts to eliminate such directions by program transformations.
The breakthrough came when Claude (Anthropic) suggested eliminating
these directions by quotient maps, and conjectured that this preserves
\mlrfs, since both the ranking functions and the loop are linear.
All material produced or suggested by it has been carefully revised
and verified or completely rewritten and simplified by the author,
who takes full responsibility for the content of this paper.
}
\ifacm
\begin{acks}
\textbf{Use of AI.} \useofai
\end{acks}
\else
\paragraph{Use of AI.}
\useofai
\fi

\iflipics
\bibliographystyle{plainurl}
\else\ifacm
\bibliographystyle{ACM-Reference-Format}
\else
\bibliographystyle{plain}

\begin{thebibliography}{}

\end{thebibliography}


\begin{thebibliography}{10}

\bibitem{AdlerB94}
Ilan Adler and Peter~A. Beling.
\newblock Polynomial algorithms for linear programming over the algebraic
  numbers.
\newblock {\em Algorithmica}, 12:436--457, 1994.

\bibitem{ADFG:2010}
Christophe Alias, Alain Darte, Paul Feautrier, and Laure Gonnord.
\newblock Multi-dimensional rankings, program termination, and complexity
  bounds of flowchart programs.
\newblock In Radhia Cousot and Matthieu Martel, editors, {\em Static Analysis
  Symposium, SAS'10}, volume 6337 of {\em LNCS}, pages 117--133. Springer,
  2010.

\bibitem{Axler24}
Sheldon Axler.
\newblock {\em Linear Algebra Done Right}.
\newblock Undergraduate Texts in Mathematics. Springer, 4th edition, 2024.

\bibitem{BagnaraM13PPDP}
Roberto Bagnara and Fred Mesnard.
\newblock Eventual linear ranking functions.
\newblock In {\em Proceedings of the 15th International Symposium on Principles
  and Practice of Declarative Programming, PPDP 2013}, pages 229--238. ACM
  Press, 2013.

\bibitem{Ben-AmramDG19}
Amir~M. Ben{-}Amram, Jes{\'{u}}s~J. Dom{\'{e}}nech, and Samir Genaim.
\newblock {M}ultiphase-{L}inear {R}anking {F}unctions and {T}heir {R}elation to
  {R}ecurrent {S}ets.
\newblock In Bor{-}Yuh~Evan Chang, editor, {\em Proceedings of the 26th
  International Symposium on Static Analysis (SAS'19)}, volume 11822 of {\em
  Lecture Notes in Computer Science}, pages 459--480. Springer, 2019.

\bibitem{Ben-AmramG13jv}
Amir~M. Ben-Amram and Samir Genaim.
\newblock Ranking functions for linear-constraint loops.
\newblock {\em Journal of the ACM}, 61(4):26:1--26:55, July 2014.

\bibitem{BG:15:CAV}
Amir~M. Ben-Amram and Samir Genaim.
\newblock Complexity of {Bradley-Manna-Sipma} lexicographic ranking functions.
\newblock In Daniel Kroening and Corina~S. Pasareanu, editors, {\em 27th Intl.
  Conference on Computer Aided Verification (CAV)}, volume 9207 of {\em LNCS},
  pages 304--321. Springer, 2015.
\newblock see also TR at http://arxiv.org/abs/1504.05018.

\bibitem{Ben-AmramG17}
Amir~M. Ben{-}Amram and Samir Genaim.
\newblock On multiphase-linear ranking functions.
\newblock In Rupak Majumdar and Viktor Kuncak, editors, {\em Computer Aided
  Verification, CAV'17}, volume 10427 of {\em Lecture Notes in Computer
  Science}, pages 601--620. Springer, 2017.

\bibitem{Ben-AmramGOW:survey}
Amir~M. Ben{-}Amram, Samir Genaim, Jo{\"e}l Ouaknine, and James Worrell.
\newblock Termination analysis of linear-constraint programs.
\newblock {\em Foundations and Trends in Programming Languages},
  10(1--2):1--145, July 2026.

\bibitem{BorrallerasBLOR17}
Cristina Borralleras, Marc Brockschmidt, Daniel Larraz, Albert Oliveras, Enric
  Rodr{\'{\i}}guez{-}Carbonell, and Albert Rubio.
\newblock Proving termination through conditional termination.
\newblock In Axel Legay and Tiziana Margaria, editors, {\em Tools and
  Algorithms for the Construction and Analysis of Systems, TACAS'17}, volume
  10205 of {\em Lecture Notes in Computer Science}, pages 99--117, 2017.

\bibitem{DBLP:conf/cav/BradleyMS05}
Aaron~R. Bradley, Zohar Manna, and Henny~B. Sipma.
\newblock Linear ranking with reachability.
\newblock In Kousha Etessami and Sriram~K. Rajamani, editors, {\em Computer
  Aided Verification, CAV'05}, volume 3576 of {\em LNCS}, pages 491--504.
  Springer, 2005.

\bibitem{Braverman06}
Mark Braverman.
\newblock Termination of integer linear programs.
\newblock In Thomas Ball and Robert~B. Jones, editors, {\em Computer Aided
  Verification, CAV'06}, volume 4144 of {\em LNCS}, pages 372--385. Springer,
  2006.

\bibitem{DBLP:conf/pldi/GonnordMR15}
Laure Gonnord, David Monniaux, and Gabriel Radanne.
\newblock Synthesis of ranking functions using extremal counterexamples.
\newblock In David Grove and Steve Blackburn, editors, {\em Programming
  Language Design and Implementation, {PLDI}'15}, pages 608--618. {ACM}, 2015.

\bibitem{HOW19}
Mehran Hosseini, Jo{\"{e}}l Ouaknine, and James Worrell.
\newblock Termination of linear loops over the integers.
\newblock In Christel Baier, Ioannis Chatzigiannakis, Paola Flocchini, and
  Stefano Leonardi, editors, {\em Proceedings of the 46th International
  Colloquium on Automata, Languages, and Programming, {ICALP} 2019}, volume 132
  of {\em LIPIcs}, pages 118:1--118:13. Schloss Dagstuhl - Leibniz-Zentrum
  f{\"{u}}r Informatik, 2019.

\bibitem{KarimovOW26}
Toghrul Karimov, Jo{\"{e}}l Ouaknine, and James Worrell.
\newblock Termination is decidable for linear constraint loops over the reals.
\newblock arXiv:2612.11770, 2026.

\bibitem{LarrazORR13}
Daniel Larraz, Albert Oliveras, Enric Rodr\'{\i}guez-Carbonell, and Albert
  Rubio.
\newblock Proving termination of imperative programs using {Max-SMT}.
\newblock In {\em Formal Methods in Computer-Aided Design, FMCAD 2013}, pages
  218--225. IEEE, 2013.

\bibitem{LeikeHeizmann15}
Jan Leike and Matthias Heizmann.
\newblock Ranking templates for linear loops.
\newblock {\em Logical Methods in Computer Science}, 11(1):1--27, 2015.

\bibitem{LenstraLL82}
Arjen~K. Lenstra, Hendrik W.~Lenstra Jr., and L{\'{a}}szl{\'{o}} Lov{\'{a}}sz.
\newblock Factoring polynomials with rational coefficients.
\newblock {\em Mathematische Annalen}, 261(4):515--534, 1982.

\bibitem{li2016depth}
Yi~Li, Guang Zhu, and Yong Feng.
\newblock The {L}-depth eventual linear ranking functions for single-path
  linear constraint loops.
\newblock In {\em 10th International Symposium on Theoretical Aspects of
  Software Engineering (TASE 2016)}, pages 30--37. IEEE, 2016.

\bibitem{Ouaknine2015siglog}
Jo\"{e}l Ouaknine and James Worrell.
\newblock On linear recurrence sequences and loop termination.
\newblock {\em ACM SIGLOG News}, 2(2):4--13, April 2015.

\bibitem{DBLP:conf/vmcai/PodelskiR04}
Andreas Podelski and Andrey Rybalchenko.
\newblock A complete method for the synthesis of linear ranking functions.
\newblock In Bernhard Steffen and Giorgio Levi, editors, {\em Verification,
  Model Checking, and Abstract Interpretation, VMCAI'04}, volume 2937 of {\em
  LNCS}, pages 239--251. Springer, 2004.

\bibitem{Rockafellar70}
R.~Tyrrell Rockafellar.
\newblock {\em Convex analysis}.
\newblock Princeton Mathematical Series. Princeton University Press, Princeton,
  N. J., 1970.

\bibitem{Schrijver86}
Alexander Schrijver.
\newblock {\em Theory of Linear and Integer Programming}.
\newblock John Wiley and Sons, New York, 1986.

\bibitem{sagemath}
{The Sage Developers}.
\newblock {\em {SageMath}, the {S}age {M}athematics {S}oftware {S}ystem
  ({V}ersion 10.10)}, 2026.
\newblock \url{https://www.sagemath.org}.

\bibitem{Tiwari:04}
Ashish Tiwari.
\newblock Termination of linear programs.
\newblock In Rajeev Alur and Doron Peled, editors, {\em Computer Aided
  Verification, CAV'04}, volume 3114 of {\em LNCS}, pages 387--390. Springer,
  2004.

\bibitem{YuanLS21}
Yue Yuan, Yi~Li, and Wenchang Shi.
\newblock Detecting multiphase linear ranking functions for single-path
  linear-constraint loops.
\newblock {\em International Journal on Software Tools for Technology
  Transfer}, 23(1):55--67, 2021.

\bibitem{ZhaoZG26}
Yuxiang Zhao, Tianqi Zhao, and Ting Gan.
\newblock Multiphase ranking and constant runtime of linear constraint loops.
\newblock arXiv:2612.20477, 2026.

\end{thebibliography}
\fi\fi

\end{document}